\documentclass[letterpaper,english,aps, prl, reprint, superscriptaddress]{revtex4-2}

\usepackage[utf8]{inputenc} 
\usepackage[T1]{fontenc}    

\usepackage{amsmath}
\usepackage{amssymb}
\usepackage{bbold}
\usepackage{graphicx}

\usepackage{appendix}

\makeatletter

\pdfpageheight\paperheight
\pdfpagewidth\paperwidth

\PassOptionsToPackage{position=top}{subfig}
\usepackage{hyperref}
\hypersetup{
	colorlinks = true,
	allcolors = blue
}

\usepackage{times}

\makeatother

\usepackage{babel}

\begin{document}

\title{On-site potential induced non-Hermitian criticality and skin mode modulation}

\author{Li Wang}
\email{liwangiphy@sxu.edu.cn}
\affiliation{Institute of Theoretical Physics, State Key Laboratory of Quantum Optics Technologies and Devices, Collaborative Innovation Center of Extreme Optics, Shanxi University, Taiyuan 030006, China}

\author{Xiuxiu Wang}
\affiliation{Institute of Theoretical Physics, State Key Laboratory of Quantum Optics Technologies and Devices, Collaborative Innovation Center of Extreme Optics, Shanxi University, Taiyuan 030006, China}

\author{Shu Chen}
\email{schen@iphy.ac.cn }
\affiliation{Beijing National Laboratory for Condensed Matter Physics, Institute
of Physics, Chinese Academy of Sciences, Beijing 100190, China}
\affiliation{School of Physical Sciences, University of Chinese Academy of Sciences,
Beijing 100049, China }

\date{\today}

\begin{abstract}
The critical non-Hermitian skin effect (cNHSE) constitutes a prominent phenomenon unique to non-Hermitian physics,  which is featured by abrupt jumps of eigenenergies in the thermodynamic limit as well as intriguing scale-free localization (SFL) in finite-size systems.
{Owing} to the unusual discontinuity at the critical point, cNHSE reveals a new class of criticality, which usually can be triggered by coupling two subsystems with dissimilar skin localization lengths, no matter how weakly.
In this work, we show that this intriguing non-Hermitian criticality can also be induced by {an arbitrarily weak uniform} on-site potential {applied only to one sublattice chain of a ladder composed of two identical reciprocal chains with non-Hermitian inter-chain couplings}. In the thermodynamic limit, the open-boundary spectrum $E_{\text{OBC}}$ changes abruptly from a line-like spectrum in the absence of the on-site potential to a loop-like spectrum in its presence. For finite-size non-Hermitian ladders, the addition of weak on-site potential gives rise to pronounced size-dependence of open-boundary spectrum and the generalized Brillouin zone (GBZ).
We further derive the analytical expression for the critical system size \(L_c\) and numerically {verify} it using physical measures such as the mean inverse participation ratio $\overline{\mathrm{IPR}}$. {SFL states emerge only} when the system size exceeds \(L_c\).
Moreover, 
{we demonstrate that the continuous change  of the uniform on-site potential can tune the skin modes in finite-size systems to SFL states and extended states}. Our study may further advance the understanding and manipulation of the intriguing cNHSE.
\end{abstract}

\maketitle

\textcolor{blue}{\em Introduction}--Non-Hermitian physics~\cite{bender98,RPP70947,NP1411,AP69249,prl121086803,prl121.026808,JPC2035043,PRX8031079,
PRX9041015,PRB99201103,PRL123066404,NP16761,PRL125126402,
PRL124086801,CPB30020506,prl128120401,PRL124056802,PRL125226402,PRL127116801,NC115491,wang2024MEprb,RMP93015005,PRX13021007,flagellateprb}, characterized by the relaxation of the Hermiticity constraint on operators, provides an efficient and powerful description for open quantum systems~\cite{AP69249}, as well as various classical platforms such as photonics~\cite{miri2019exceptional, weidemann2020topological}, acoustics~\cite{zhu2014pt}, lumped-element topolectrical circuits~\cite{hofmann2020reciprocal}, and mechanical oscillator lattices~\cite{ghatak2020observation}.
The non-Hermiticity originating from nonreciprocal coupling or gain and loss is found to give rise to a wide range of exotic effects that are absent in Hermitian frameworks, including the non-Hermitian skin effect~\cite{prl121086803, Zhang2022,Manna2023,PhysRevB.109.115407}, exceptional-point (EP) degeneracy~\cite{Ozdemir2019,Li18,Parto,PhysRevLett.123.066405}, edge burst~\cite{prl128120401, CPB30020506, PhysRevB.111.174305}, loss-induced topological phase~\cite{rudner2009topological}, complex mobility edge~\cite{wang2024MEprb, flagellateprb,li2024ringprb} and scale-free localization (SFL)~\cite{NC115491, li2021impurity,yokomizo2021scaling}.

Among these intriguing non-Hermitian phenomena, the critical non-Hermitian skin effect (cNHSE)~\cite{NC115491,Okuma2019} has attracted particular attention.
It reveals an unconventional form of non-Hermitian criticality, which is markedly distinct from conventional quantum critical behavior in Hermitian or other non-Hermitian systems.
Specifically, within the scenario of the cNHSE, when the relevant parameter crosses the critical point, the energy spectra and eigenstates of the non-Hermitian system undergo abrupt jumps in the thermodynamic limit, instead of permitting continuous interpolation of the spectra across the two phases as seen in conventional Hermitian or non-Hermitian phase transitions. Generally, this exotic behavior will be triggered when two or more subsystems with different skin decay lengths are coupled, typically a Hatano-Nelson (HN)~\cite{HN} chain paired with another HN chain having opposite skin localization direction, no matter how weak the coupling strength is. The emergence of  cNHSE indicates that the zero-coupling limit and the thermodynamic limit do not commute. For such non-Hermitian systems, it is no longer feasible to obtain the thermodynamic-limit generalized Brillouin zone (GBZ) by inserting finite-size open-boundary-condition (OBC) spectra into the characteristic equation as in conventional treatments~\cite{prl121086803}. Alternatively, finite-size GBZ~\cite{qin2023universal} should be adopted, which in general does not coincide with the GBZ in the thermodynamic limit and exhibits pronounced size-dependent behavior.

On the other hand, systems with critical non-Hermitian skin effect exhibit fascinating scale-free localization behaviors in the finite-size regime.
These scale-free localization states decay exponentially in space, and interestingly, its decay length is proportional to the system size, exhibiting evident size dependence.
This has aroused substantial interest in the physics community, with many new realizations or mechanisms of the SFL states being identified.
Besides the induction of the SFL states via weak coupling between two chains with dissimilar non-reciprocal accumulations~\cite{NC115491,yokomizo2021scaling} as mentioned above, such states can also be engineered by introducing single-site non-Hermiticity or impurities~\cite{li2021impurity, PhysRevB.107.134121,PhysRevB.108.L161409, PhysRevB.110.214206,Wang_2023_scalefree, PhysRevB.109.L140102,wang2025impurity,davies2025twoscale, guo2024scaletailored,fu2023hybrid}. Additional studies have revealed that SFL states can likewise be induced under interesting M\"obius boundary conditions~\cite{nnpf-8pxq}, generalized boundary conditions~\cite{PhysRevB.111.L140201, PRL127116801}, or long-range hoppings~\cite{PhysRevB.108.085418,PhysRevLett.131.103604}.

In this work, we show that a uniform weak on-site potential applied to only one chain can also induce the non-Hermitian criticality  and give rise to the scale-free localization states in finite-size two-chain systems.
To be concrete, we construct a brief model which is composed of two standard and minimal one-dimensional Hermitian chains.
The two Hermitian chains are coupled by cross couplings of equal magnitude, and the non-Hermiticity originates solely from the sign difference between them.
At first glance, one would intuitively expect that such a model configuration should not exhibit the non-Hermitian skin localization, since the total effective hopping strengths for particles to the left and right are equal. However, explicit numerical calculations of the eigenstates and rigorous analytical analysis of the GBZ show that the non-Hermtian skin effect emerges in this minimal model.
Moreover, so long as a uniform weak on-site potential is applied to one of the chains, the critical non-Hermitian skin effect emerges in the system no matter how weak the on-site potential is.
In the thermodynamic limit, the eigenenergies, eigenstates and GBZs of the minimal model undergo an abrupt change as the uniform on-site potential on one of the chains varies from weak values down to exact zero.
The physical properties exhibits clear size dependence for finite-size lattices.
The finite-size \text{OBC} spectrum and finite-size GBZ evolve with increasing lattice size and gradually approach the results in the thermodynamic limit.
Furthermore, under the finite-size condition, the weak on-site potential renders the normal non-Hermitian skin state into scale-free localization state.
Finally, we show that the simple on-site potential can also be used to realize convenient skin mode modulation in such a non-Hermitian ladder model.

\begin{figure}[tp]
\includegraphics[width=8.8cm]{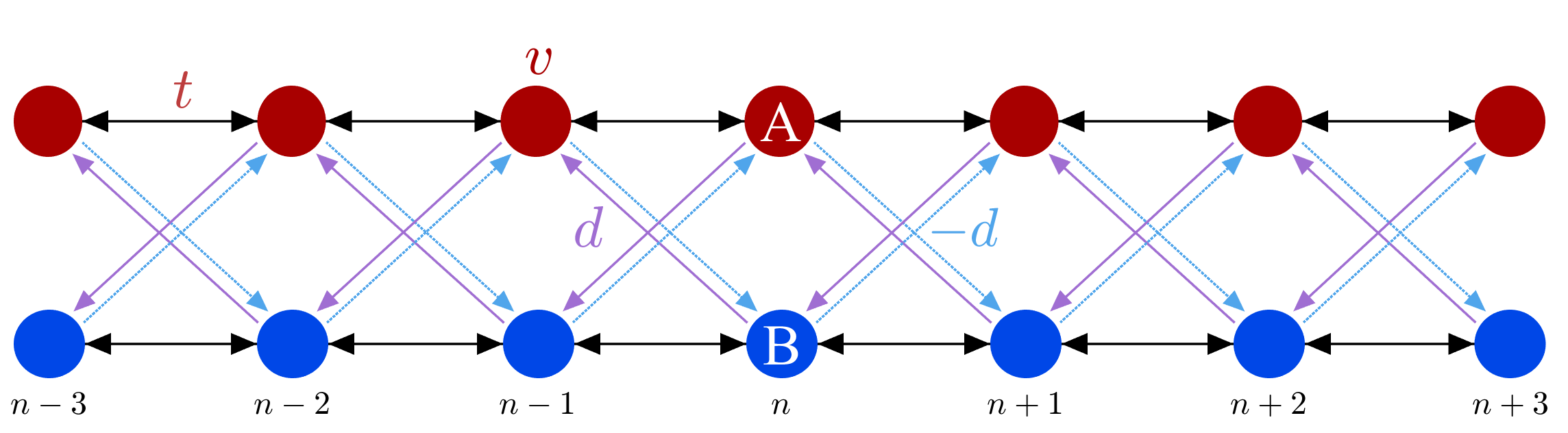}
\caption{ Schematic diagram of the non-Hermitian ladder model, which consists of two reciprocal one-dimensional lattice chains with nonreciprocal cross coupling between them.
The red and blue circles represent the sites in sublattices A and B, respectively.
The strength of the reciprocal hopping along the horizontal direction is $t$, while the leftward and rightward cross hopping amplitudes are $d$ and $-d$, respectively.
An on-site potential denoted by $v$ exists only on the sites of sublattice A.}
\label{Fig01}
\end{figure}

\begin{figure}[tbp]
\includegraphics[width=8.7cm]{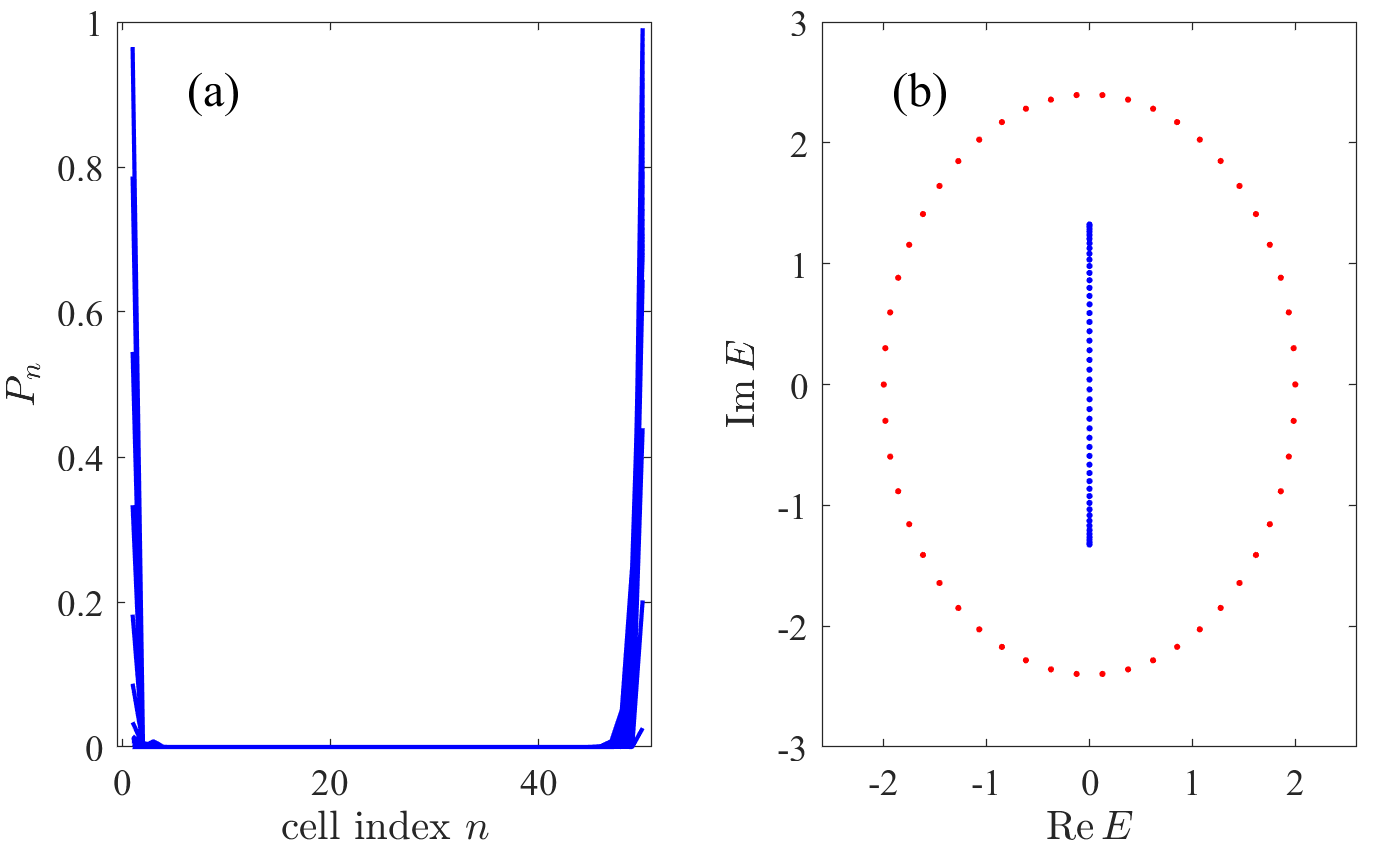}
\caption{Example of non-Hermitian skin effect in a finite-size non-Hermitian ladder with balanced hopping magnitudes.
(a) The probability distribution $P_n$ for all the eigenstates of the finite-size non-Hermitian ladder with  $L=50$ unit cells as a function of unit cell index $n$.
Explicitly, $P_n=\sum_{\alpha}|\psi_{n,\alpha}|^2$.
The hopping amplitude within each of the two identical one-dimensional chains is \(t=1\), the interchain cross-coupling strength is \(d=1.2\), and the on-site potential on chain A is \(v=0\).
(b) The corresponding open-boundary spectrum (blue points) and periodic-boundary spectrum (red points) of the finite-size non-Hermitian ladder.
}\label{Fig02}
\end{figure}

\textcolor{blue}{\em The model and on-site potential induced criticality}--For a brief and concrete illustration, we construct a minimal model which comprises two generic reciprocal one-dimensional chains, with non-Hermiticity confined exclusively to interchain cross-couplings of equal magnitude.
The model, as shown in Fig.~\ref{Fig01}, can be well described by the following tight-binding two-band Hamiltonian,
\begin{align}
H = \sum_{n} \Big[  &t (c_{n,A}^{\dagger} c_{n+1,A} + c_{n+1,A}^{\dagger} c_{n,A} )+ v c_{n,A}^{\dagger} c_{n,A}  \nonumber  \\
+&t (c_{n,B}^{\dagger} c_{n+1,B} + c_{n+1,B}^{\dagger} c_{n,B} )   \nonumber \\
+ &d( c_{n,A}^{\dagger} c_{n+1,B} +  c_{n,B}^{\dagger} c_{n+1,A} )   \nonumber \\
- &d( c_{n+1,A}^{\dagger} c_{n,B} +  c_{n+1,B}^{\dagger} c_{n,A} ) \Big],  \label{Eq1}
\end{align}
where $c^{\dagger}_{n,\alpha}$ and $c_{n,\alpha}$ are the creation and annihilation operators of fermions at sublattice site $\alpha$ of unit cell $n$, respectively.
$\alpha$ denotes either $A$ or $B$.
$t$ is the intra-chain hopping amplitude in the horizontal direction, while $d$ and \(-d\) correspond to inter-chain cross-hopping strengths for leftward and rightward hopping, respectively. $v$ denotes the on-site potential of the $A$ chain. To be concrete, we assume \(t, d > 0\) in this minimal model.

By means of the Fourier transform $c_{n, \alpha} = \frac{1}{\sqrt{L}} \sum_{k} e^{ikn} c_{k, \alpha}$ with \(L\) being the total number of unit cells, one can obtain the momentum-space Hamiltonian for the model in Eq.~(\ref{Eq1}) under periodic boundary condition (PBC) as follows,
\begin{align}
H(k)=
\begin{pmatrix}
t e^{ik}+te^{-ik}+v & d e^{ik} - de^{-ik} \\[6pt]
d e^{ik} - de^{-ik} & t e^{ik} + te^{-ik}
\end{pmatrix},  \label{Eq2}
\end{align}
where $k$ is the Bloch wave number and is real.
Correspondingly, the energy eigenvalues of the Hamiltonian (\ref{Eq1}) under PBC are given by,
\begin{align}
E_{\text{PBC}}^{\pm}(k)= 2 t \cos k +\frac{v}{2}\pm \sqrt{2 d^2 \cos(2k)-2d^2+\frac{v^2}{4} }. \label{Eq3}
\end{align}

\begin{figure}[tbp]   
\includegraphics[width=8.7cm]{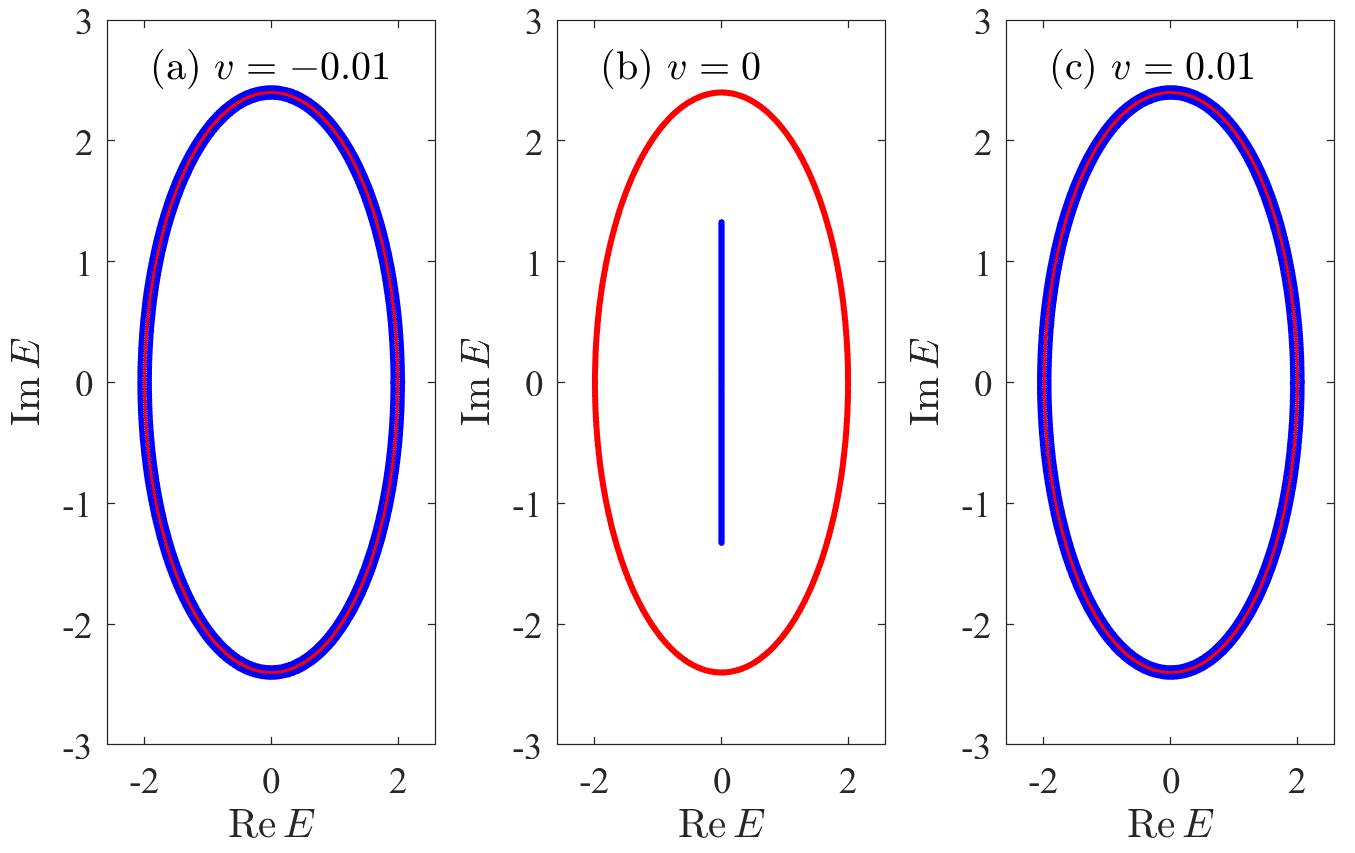}
\caption{Thermodynamic limit energy spectra of the non-Hermitian ladder model under open (in blue) and periodic (in red) boundary conditions.
The OBC energy spectra exhibit a discontinuous jump when passing through the critical point $v=0$, manifesting the intriguing critical non-Hermitian skin effect~\cite{NC115491}. Other parameters are $t=1$, $d=1.2$.
}\label{Fig03}
\end{figure}

On the other hand, for open boundary conditions, the eigenvalues $E_\text{OBC}$ can be computed numerically in real space by solving the eigen-equation $H\vert \psi\rangle=E_{\text{OBC}} \vert \psi\rangle$ with $\vert \psi\rangle= (...,\psi_{n,A}, \psi_{n,B},...)^T$, explicitly written as,
\begin{equation}
\left\{
\begin{aligned}
t \psi_{n-1,A} -d \psi_{n-1,B} +d \psi_{n+1,B} & \\
 + t \psi_{n+1,A}+v \psi_{n,A}&= E_{\text{OBC}} \psi_{n,A}, \\
t \psi_{n-1,B} -d \psi_{n-1,A} +d \psi_{n+1,A}& \\
+ t \psi_{n+1,B} &= E_{\text{OBC}} \psi_{n,B}.
\end{aligned}
\right. \label{Eq4}
\end{equation}
In accordance with the theory of linear difference equations~\cite{elaydi2005introduction,kelley2001difference,prl121086803}, the local amplitudes $\vert \psi_{n,\alpha}\rangle$ of wave functions $\vert \psi\rangle$ admit the following complete linear decomposition,
\begin{equation}
\begin{pmatrix}
\psi_{n,\mathrm{A}} \\
\psi_{n,\mathrm{B}}
\end{pmatrix}
=
\sum_{j=1}^{4}
(\beta_j)^n
\begin{bmatrix}
\phi_{\mathrm{A}}^{(j)} \\
\phi_{\mathrm{B}}^{(j)}
\end{bmatrix}.   \label{Eqansatz}
\end{equation}
Substituting Eq.~(\ref{Eqansatz}) into Eq.~(\ref{Eq4}) yields,
\begin{equation}
\begin{pmatrix}
t \beta + t \beta^{-1}+v & d \beta - d \beta^{-1} \\
d \beta - d \beta^{-1} & t \beta + t \beta^{-1}
\end{pmatrix}
\begin{pmatrix}
\phi_\mathrm{A} \\
\phi_\mathrm{B}
\end{pmatrix}
= E_\mathrm{OBC}
\begin{pmatrix}
\phi_\mathrm{A} \\
\phi_\mathrm{B}
\end{pmatrix},
\label{EqchpM}
\end{equation}
where \(\beta\) is shorthand for \(\beta_j\), and \(\phi_\alpha\)  for \(\phi_\alpha^{(j)}\), as Eq.~(\ref{EqchpM}) is independent of $j$.
And the condition for nontrivial \(\phi_\mathrm{A}\) and \(\phi_\mathrm{B}\) yields the characteristic equation as follows,
\begin{align}
&\left(t^2 - d^2\right)
+ t\left(v - 2E_{\text{OBC}}\right) \beta  \nonumber \\
&+ \left(2d^2 + E_{\text{OBC}}^2 + 2t^2 - E_{\text{OBC}} v\right) \beta^2 \nonumber \\
&+ t\left(v - 2E_{\text{OBC}}\right)\beta^3     \nonumber   \\
&+ \left(t^2 - d^2\right) \beta^4=0.       \label{EqChp}
\end{align}
Accordingly, for each $E_{\text{OBC}}$ value, there exist four roots \(\beta=\beta_j\) (\(j=1,2,3,4\)), which are ordered such that \(|\beta_1| \le |\beta_2| \le |\beta_3| \le |\beta_4|\) throughout this work.

From the non-Hermitian ladder sketched in Fig.~\ref{Fig01}, one can observe that when the on-site potential \(v\) of $A$ chain is zero, taking the unit cell as a whole, the total magnitudes of the effective hopping amplitudes for particles jumping leftward and rightward are equal, i.e., the hopping strengths are balanced. Thus, there is no prominent tendency for boundary localization. Intuitively, one expects the eigenstates of the system to be extended, or at least to exhibit no preference toward the boundary.
However, direct numerical diagonalization of the finite-size lattice for this model demonstrates the non-Hermitian skin effect, as shown in Fig.~\ref{Fig02}.
Interestingly, the \text{OBC} energy spectra of the ladder exhibit purely imaginary values.
And remarkably, upon the addition of on-site potential $v$ to chain $A$, even though very weak, the intriguing non-Hermitian criticality~\cite{NC115491,Okuma2019} emerges.
As shown in Fig.~\ref{Fig03},  the OBC spectra in the thermodynamic limit of the model in Eq.~(\ref{Eq1}) demonstrate a abrupt jump from pure imaginary to general complex values, even though the on-site potential $v$ of chain $A$ only varies from zero to a very small nonvanishing value. In sharp contrast, the {change} of PBC spectra shown in red in Fig.~\ref{Fig03} {remains} continuous all the time as the on-site potential $v$ varies.
Additionally, for weak on-site potential $v$ ($0<|v|\ll t, d$), the thermodynamic-limit OBC spectra coincide with the corresponding PBC spectra.

\begin{figure}[tbp]   
\includegraphics[width=8.7cm]{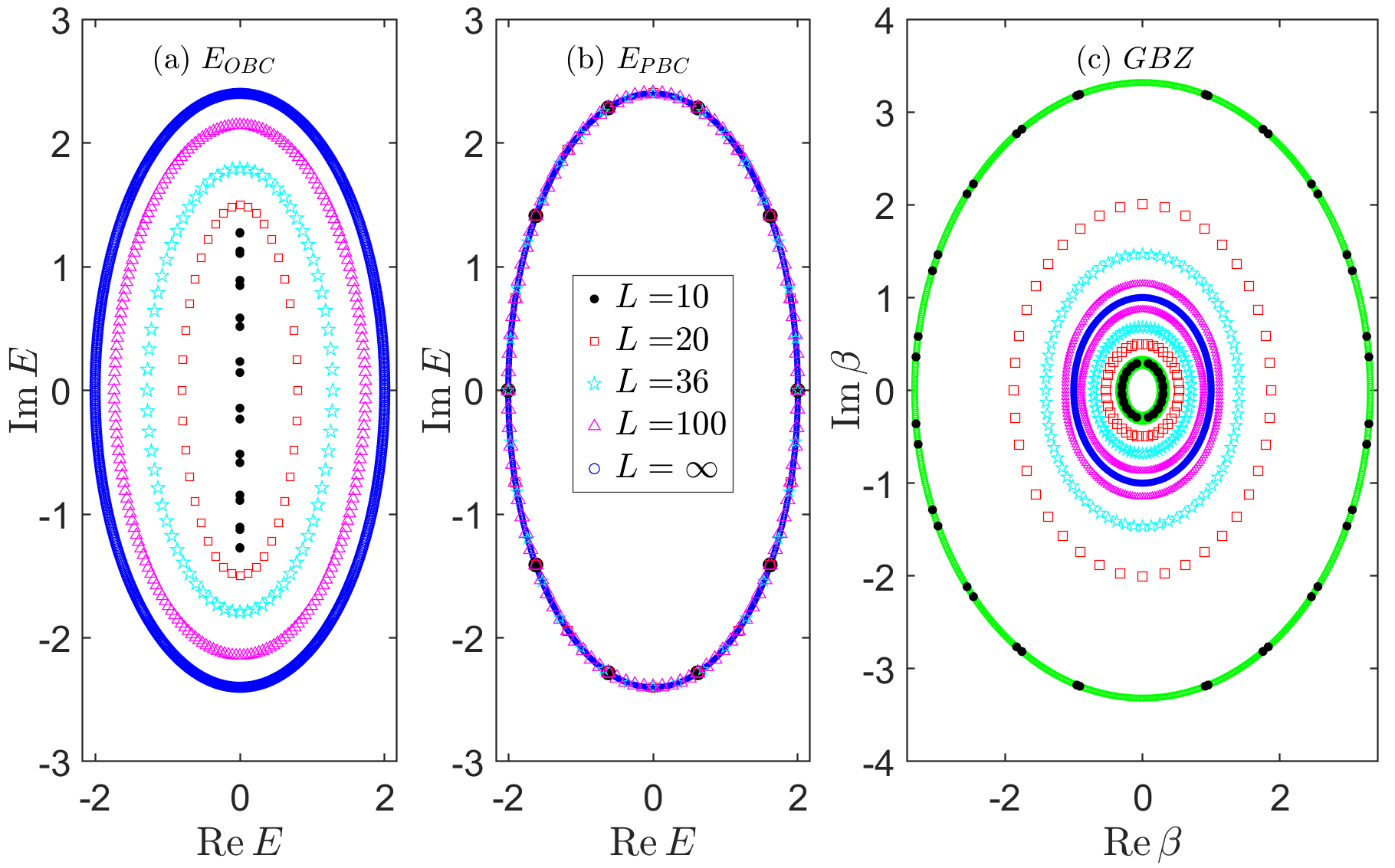}
\caption{Size-dependence of the energy spectra and the generalized Brillouin zones of the non-Hermitian ladder model.
(a) OBC energy spectra at several system sizes $L$.
(b) PBC energy spectra at several system sizes $L$.
(c) GBZs with varying system size $L$.
Distinct markers correspond to different system sizes $L$, as indicated by the legend in panel (b).
Model parameters are $t=1$, $d=1.2$, $v=10^{-5}$.
Additionally, GBZ for zero on-site potential $v$ (green curve) is also included for comparison.
}\label{Fig04}
\end{figure}

 \textcolor{blue}{\em Size-dependent effects and on-site potential induced scale-free localization states}--For finite-size systems, which are away from the thermodynamic limit and accessible in the present-day physics laboratories, the model in Eq.~(\ref{Eq1}) with very weak on-site potential $v$ (i.e., $0<|v|\ll t, d$) exhibits interesting finite-size effects.

 In Fig.~\ref{Fig04}(a), the finite-size OBC spectra $E_{\text{OBC}}$ are demonstrated, which display unambiguous dependence of $E_{\text{OBC}}$ on system size $L$.
For sufficiently small system size $L<L_c$ with $L_c$ being a critical value to be addressed later, the OBC spectra appear as a line. Explicitly, for the non-Hermitian ladder model in Eq.~(\ref{Eq1}) with $t=1$, $d=1.2$, $v=10^{-5}$ and $L=10$, they are distributed exclusively along the imaginary axis.
Subsequently, with increasing system size $L$, the corresponding OBC spectra  evolve continuously from a line into a loop and then gradually approaches the $E_{\text{OBC}}$ (in blue) of the thermodynamic limit.
And in stark contrast, the PBC energy spectra $E_{\text{PBC}}$ exhibit obvious insensitivity to the system size $L$. As shown in Fig.~\ref{Fig04}(b), for different system sizes $L$, the corresponding energy spectra collapse onto the same loop.

Correspondingly, the finite-size GBZs~\cite{qin2023universal} are presented in Fig.~\ref{Fig04}(c), which are computed numerically by substituting the finite-size OBC energies $E_{\text{OBC}}$ into the characteristic equation Eq.~(\ref{EqChp}) and figuring out the $\beta$ solutions,
For each value of  $E_{\text{OBC}}$ of the finite-size non-Hermitian ladder, one obtains four solutions ordered as $|\beta_1| \le |\beta_2|  \le|\beta_3| \le |\beta_4| $.
The finite-size GBZ  with system size $L$ is composed of both $\beta_2$ and $\beta_3$.
Size dependence is also clearly manifested in the finite-size GBZs. As shown in Fig.~\ref{Fig04}(c), with the system size $L$ varying from small to big, the finite-size GBZ asymptotically converges toward the thermodynamic-limit GBZ (in blue) from both sides.

\begin{figure}[tbp]   
\includegraphics[width=8.7cm]{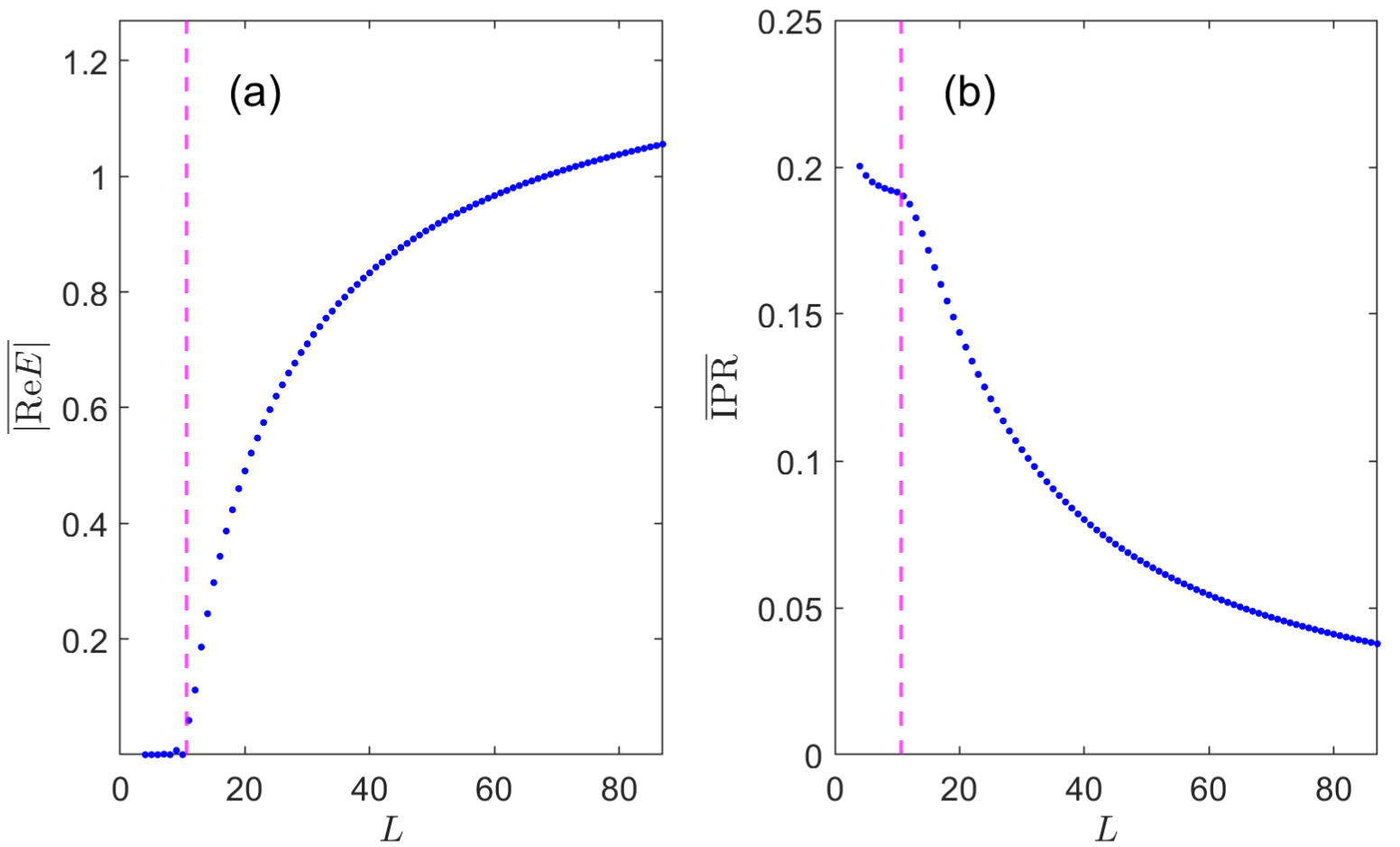}
\caption{
(a) The average magnitude of the real part of energy eigenvalues $\overline{|\mathrm{Re}E|}$ versus system size $L$.
(b) The mean inverse participation ratio $\overline{\mathrm{IPR}}$ versus system size $L$.
The magenta dashed line represents the critical system size $L_c=10.65$ computed according to Eq.~(\ref{Lca}).
Model parameters are $t=1$, $d=1.2$, $v=10^{-5}$.
}\label{Fig05}
\end{figure}

We now analyze the critical size \(L_\mathrm{c}\), across which the energy spectrum of the finite-size non-Hermitian ladder transitions from line spectra to closed-loop spectra.
As shown in Fig.~\ref{Fig04}(c), rather than approaching the thermodynamic-limit GBZ for nonzero on-site potential $v$ (blue curve), the finite-size GBZ at small sizes $L$ collapse onto thermodynamic-limit GBZ of zero on-site potential (green curve), which we have also included in Fig.~\ref{Fig04}(c) for comparison.
Therefore, the critical system size $L_c$ can be determined by analyzing the onset at which the finite-size GBZ with weak on-site potential $v$ collapses onto the thermodynamic-limit GBZ of the case with zero on-site potential; concurrently, the loop-like $E_{\text{OBC}}$ spectra  turn into line spectra.

\begin{figure}[tbp]   
\includegraphics[width=8.7cm]{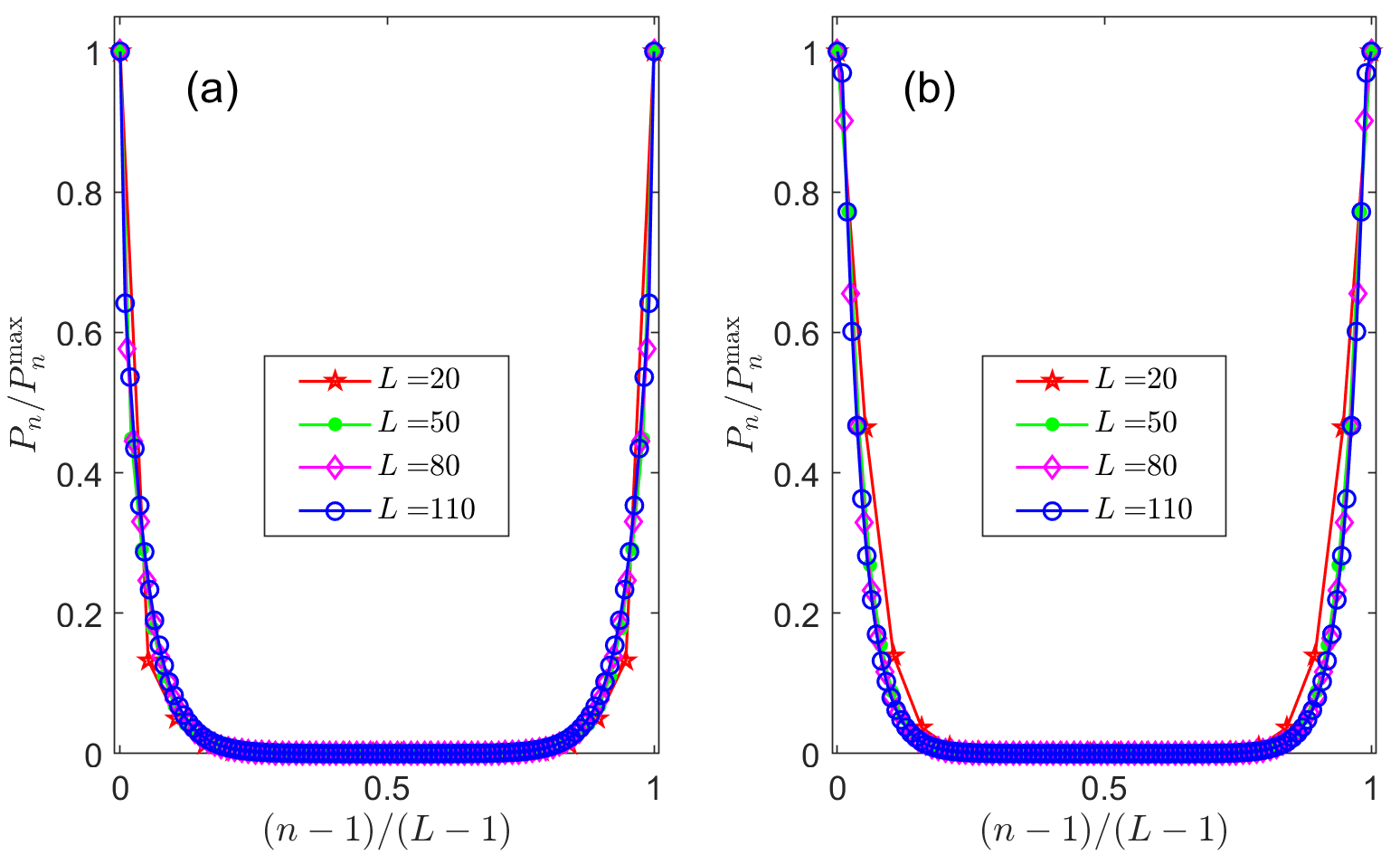}
\caption{
Scale-free localization states induced by weak on-site potential $v$ in the non-Hermitian ladder model.
(a) The rescaled probability distribution of the eigenstate corresponding to the eigenenergy $E_{\mathrm{OBC}}$ with largest real part for various system sizes $L$.
(b) The rescaled probability distribution of the eigenstate corresponding to the eigenenergy $E_{\mathrm{OBC}}$ with largest imaginary part for various system sizes $L$.
Model parameters are $t=1$, $d=1.2$, $v=10^{-5}$.
}\label{Fig06}
\end{figure}

\begin{figure*}[tbp]   
\includegraphics[width=17.3cm]{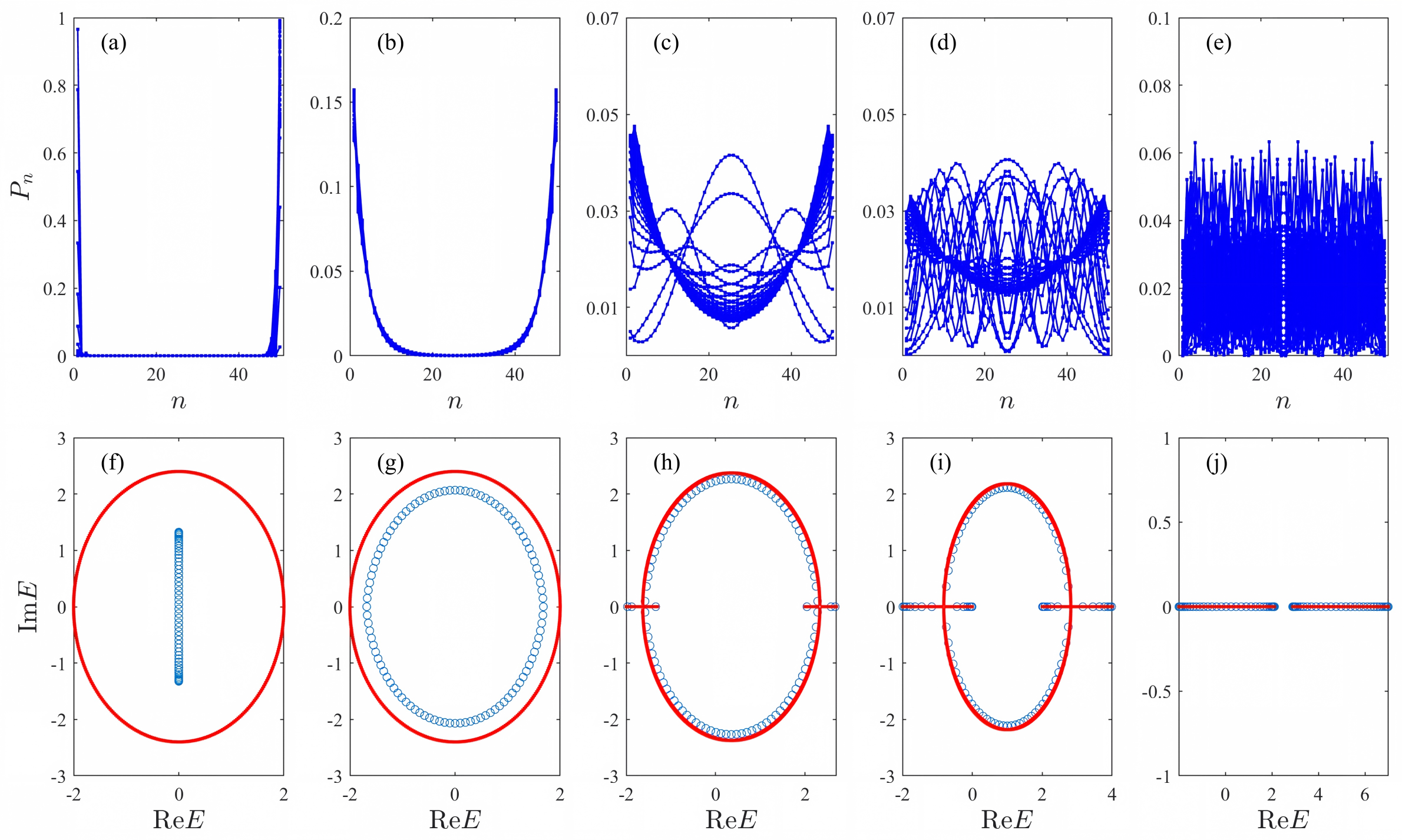}
\caption{
On-site potential induced skin mode modulation in the finite-size  non-Hermitian ladders described by Eq.~(\ref{Eq1}) .
The first row illustrates the evolution of the eigenstates as the on-site potential $v$ at $A$ sublattice is tuned from zero, through weak values, to larger values.
The second row, corresponding to the first row panel by panel, shows the structural evolution of the finite-size open-boundary energy spectrum \(E_\text{OBC}\) (blue circles) as $v$ varies. Correspondingly, the periodic-boundary energy spectrum \(E_\text{PBC}\) (red dots) is also plotted in each panel for reference against \(E_\text{OBC}\). Each column corresponds to a fixed value of the on-site potential.
(a), (f): $v=0$; (b), (g): $v=0.001$; (c), (h): $v=0.7$; (d), (i): $v=2$; (e), (j): $v=5$.
Other model parameters are $t=1$, $d=1.2$, and $L=50$.
}\label{Fig07}
\end{figure*}

For an analytical treatment of the finite-size GBZ, the open boundary condition $\psi_{0,\alpha}=\psi_{L+1,\alpha}=0$ should be considered alongside the bulk characteristic equations Eq.~(\ref{EqChp}), and their combination yields the boundary equations as follows,
\begin{align}
&\mathcal{D}_{14}\mathcal{D}_{23}\left[\left(\beta_1\beta_4\right)^{L+1}+\left(\beta_2\beta_3\right)^{L+1}\right]  \nonumber \\
&-\mathcal{D}_{13}\mathcal{D}_{24}\left[\left(\beta_1\beta_3\right)^{L+1}+\left(\beta_2\beta_4\right)^{L+1}\right] \nonumber \\
&+\mathcal{D}_{12}\mathcal{D}_{34}\left[\left(\beta_1\beta_2\right)^{L+1}+\left(\beta_3\beta_4\right)^{L+1}\right] = 0, \label{EqBoundary}
\end{align}
in which $\mathcal{D}_{ij}$ are defined as
\begin{align}
\mathcal{D}_{ij}
=\frac{
(E_{\mathrm{OBC}}-v)(1+\beta_i\beta_j)
-2t(\beta_i+\beta_j)
}{
d(\beta_i^2-1)(\beta_j^2-1)/(\beta_j-\beta_i)
},
\end{align}
with $i$, $j=1$, $2$, $3$, $4$.
In the large $L$ limit, Eq.~(\ref{EqBoundary}) can be approximated by
\begin{equation}
-\mathcal{D}_{13}\mathcal{D}_{24}\left(\beta_2\beta_4\right)^{L+1}+\mathcal{D}_{12}\mathcal{D}_{34} \left(\beta_3\beta_4\right)^{L+1}=0,  \label{Eqbs}
\end{equation}
which retains only the two leading terms on the left-hand side of Eq.~(\ref{EqBoundary}).
Given that $v$ is small, the four perturbative solutions of Eq.~(\ref{EqChp}) can be obtained via perturbation theory. By substituting these roots into Eq.~(\ref{Eqbs}) leads to an expression as follows,
\begin{align}
\beta_2^{\,2L+2}
\simeq
\frac{t^2}{4d^2}
\frac{E_{\mathrm{OBC}}^2-4(t^2-d^2)}
{\bigl(4t^2-E_{\mathrm{OBC}}^2\bigr)^2}v^2, \label{Eqbeta2}
\end{align}
retaining terms up to the second order of the weak on-site potential $v$.
As demonstrated in Figs.~\ref{Fig03}(a) and \ref{Fig03}(c), \(E_{\text{OBC}}\) coincide with \(E_{\text{PBC}}\)  in the thermodynamic limit for weak on-site potential $v$, so one can approximate \(E_{\text{OBC}}\) in Eq.~(\ref{Eqbeta2}) by \(E_{\text{PBC}}\) to facilitate analytical treatment.
For example, at $k=\pi/2$, the magnitude of $\beta_2$ for the finite-size GBZ can be explicitly written as
\begin{align}
\vert \beta_2\vert \simeq \left \vert\frac{t^2 v}{4d \left( d^2 +  t^2\right)} \right \vert ^{\frac{1}{L+1}}. \label{beta2k}
\end{align}
As mentioned above, at the critical system size $L_c$, the finite-size GBZs with and without on-site potential $v$ coincide.
And the magnitude of \(\beta\) of the finite-size GBZ in the absence of on-site potential $v$  that corresponds to Eq.~(\ref{beta2k}) is $r=\sqrt{\vert (t-d) / (t+d) \vert} $.
Letting $\vert \beta_2\vert=r $, one can arrive at an approxiate formula for $L_c$ as follows,
\begin{align}
L_c
\simeq
\frac{2\ln\!\left|\dfrac{4d(t^2+d^2)}{t^2v}\right|}
{\ln\!\left|\dfrac{t+d}{t-d}\right|}-1. \label{Lca}
\end{align}

As shown in Fig.~\ref{Fig05}, the critical system size $L_c$ given by Eq.~(\ref{Lca}), which is denoted by the magenta dashed line, is in good agreement with the numerical results.
In Fig.~\ref{Fig05}(a), we compute the average magnitude $\overline{|\mathrm{Re}E|}$  of the real part of the energy eigenvalues as a function of system size $L$.
For the setup considered in this work, the energy spectrum is purely imaginary for small system sizes and becomes a loop-like spectrum at large sizes. Hence, $\overline{|\mathrm{Re}E|}$ can be used to characterizes the transition of the system's spectrum from a line spectrum to a loop-like spectrum.
Apparently, \(L_c\) nicely signals the transition of $\overline{|\mathrm{Re}E|}$ from zero to a nonzero value as the system size $L$ increases.
To be more physical, we compute the mean inverse participation ratio (IPR) in Fig.~\ref{Fig05}(b) to further quantify this transition, which is calculated as
\(\overline{\mathrm{IPR}} = \frac{1}{2L}\sum_{i, n,\alpha}|\psi_{n,\alpha}^i|^4\), where $i$ labels the eigenstate, $n$ denotes the unit cell index, and \(\alpha=A,B\).
The mean inverse participation ratio $\overline{\mathrm{IPR}}$  is a standard quantity widely used to characterize the overall localization property in various systems, with its variation from 0 to unity corresponding to enhanced localization.
Here in Fig.~\ref{Fig05}(b), $\overline{\mathrm{IPR}}$ clearly demonstrates the transition of the non-Hermitian ladder's localization properties as the system size varies, and the transition point agrees well with the critical system size $L_c$ given by the analytical estimate Eq.~(\ref{Lca}).
Thus, the critical system size $L_c$ signifies not only the transition of the spectra structure but also the overall localization properties of the eigenstates for finite-size systems.

For the finite-size non-Hermitian ladder model with system size $L>L_c$, Eqs.~(\ref{Eqbeta2}) and (\ref{beta2k}) demonstrate that  the eigenstate's localization length, given by $-1/log|\beta_2|$,  scales linearly with the system size.
This means that the corresponding eigenstates are scale-free localization  states~\cite{NC115491,li2021impurity}, which are induced by weak on-site potential $v$ in the setup considered in this work.
In Fig.~\ref{Fig06}, we present the spatial probability distributions $P_n$ of two representative eigenstates for various system sizes $L$ in units of unit cell.
One eigenstate corresponds to the open-boundary eigenenergy $E_{\mathrm{OBC}}$ with the largest real part, and the other to that with the largest imaginary part. Upon rescaling \(P_n\) by its maximum and the cell index $n$ by the system size, one observes that both of these eigenstates for different system sizes collapse onto their respective curves, which is precisely the characteristic signature of the scaling invariance of the SFL states.

\textcolor{blue}{\em Skin mode modulation via on-site potential in finite-size non-Hermitian ladders}--The on-site potential $v$ is capable of not only inducing non-Hermitian criticality in the minimal model described by Eq.~(\ref{Eq1}),
but also enabling continuous tuning of the preexisting skin modes in the scenario of finite-size non-Hermitian ladders of Eq.~(\ref{Eq1}).
In Fig.~\ref{Fig07}, we take the finite-size non-Hermitian ladders with fixed system size $L=50$ as concreted example and demonstrate the skin mode modulation induced by the on-site potential $v$ in detail.
Each column in Fig.~\ref{Fig07} corresponds to a different on-site potential \(v\), taking values \(0,\,0.001,\,0.7,\,2,\,5\).
As shown in the first row of Fig.~\ref{Fig07}, in the finite lattice system with \(L=50\), evident bipolar skin modes are exhibited when the the on-site potential $v$ is absent (see Fig.~\ref{Fig07}a). Then upon introducing a weak nonzero on-site potential $v$, the skin modes are converted into the scale-free localization (SFL) states as shown in Fig.~\ref{Fig07}(b). As we increase the magnitude of the on-site potential $v$ in Fig.~\ref{Fig07}(c) and Fig.~\ref{Fig07}(d), the number of SFL states gradually decreases. Eventually, all eigenstates of the finite non-Hermitian ladder turn into extended states, see Fig.~\ref{Fig07}(e).

Correspondingly, we present the energy-spectrum structures of the finite-size open-boundary eigenenergies $E_{\text{OBC}}$ (denotes by blue circles) in the second row of Fig.~\ref{Fig07}, which are in one-to-one correspondence with those eigenstates in the first row.
In addition, the periodic boundary energy spectra $E_{\text{PBC}}$ at the thermodynamic limit are also provided in each panel as a reference to \(E_{\text{OBC}}\), which are denoted by red points Fig.~\ref{Fig07}.
Clearly, as shown in Fig.~\ref{Fig07}(f), one can observe that the energy spectra under open boundary conditions (OBC) and periodic boundary conditions (PBC) differ substantially in the absence of on-site potential $v$, with one line-shaped and the other loop-like.
As is well known, this pronounced difference in the energy spectra $E_{\text{OBC}}$ and $E_{\text{PBC}}$ constitutes a characteristic signature accompanying the non-Hermitian skin effect (NHSE)~\cite{prl121086803}.
When the on-site potential of very small strength is introduced, the PBC spectrum remains loop-shaped, whereas the OBC spectrum transforms from line segment into a loop and tends to approach the PBC spectrum (see Fig.~\ref{Fig07}g), which serves as a characteristic signature accompanying the cNHSE. At the same time, the quantum eigenstates of the finite-size non-Hermitian ladder exhibit intriguing scale invariance.
In Fig.~\ref{Fig07}(h) and Fig.~\ref{Fig07}(i), as the on-site potential $v$ is increased, the OBC spectrum gradually approaches the PBC spectrum, and some OBC energy eigenvalues coincide with their PBC counterparts. For the  finite-size non-Hermitian ladders considered here, that corresponds to the situation, where a subset of eigenstates  transitions from SFL states to extended states.
Further increasing the on-site potential $v$ in Fig.~\ref{Fig07}(j), the OBC spectrum fully coincides with the PBC spectrum, the difference between \(E_\text{OBC}\) and \(E_\text{PBC}\) vanishes. Correspondingly, non-Hermitian skin states totally disappear and all eigenstates of the system become extended states.
Additionally, an interesting observation deserves mention:  the finite-size OBC spectrum $E_{\text{OBC}}$ evolves from a purely imaginary spectrum into a fully real spectrum as the skin modes are continuously tuned via on-site potential $v$. {We note that the emergence of real spectrum is due to the existence of a pseudo-Hermicity:  $H^{\dagger}(k)=\sigma_z H(k) \sigma_z$ }.

\textcolor{blue}{\em Summary}--In summary, we investigate the exotic critical non-Hermitian skin effect in detail {in a ladder system different from the typical scheme of weakly coupling two isolated chains with distinct skin lengths. We demonstrate that} the introduction of a simple uniform on-site potential {on one of the sublattice of two identical chains with non-Hermitian inter-chain cross couplings} can also induce the intriguing non-Hermitian criticality associated with the cNHSE.
To elucidate this in detail, we construct a minimal model which is composed of two identical reciprocal chains coupled by inter-chain cross couplings of equal-magnitude.
Despite the apparent absence of boundary bias in the model structure, the model hosts a prominent bipolar skin effect under open boundary conditions.
Remarkably, the critical non-Hermitian skin effect emerges once a uniform on-site potential $v$, however weak, is introduced on one of the two sublattices.
In the thermodynamic limit, the open-boundary spectrum of this non-Hermitian system undergoes an abrupt jump from a purely imaginary line spectrum in the absence of the on-site potential to a loop spectrum upon introducing an arbitrarily weak on-site potential to sublattice A.
On the other hand, in finite-size systems away from the thermodynamic limit, the introduction of a weak on-site potential gives rise to interesting size-dependent behaviors.
Above the critical system size $L_c$, the finite-size energy spectra $E_{\text{OBC}}$ and the corresponding finite-size GBZ exhibit evident dependence on the system size and gradually converge to their counterparts in the thermodynamic limit.
We derive the analytical formula for $L_c$ and verify it numerically by observing the real-part of the eigenenergies and computing the mean inverse participation ratio.
It is shown that simple on-site potential can also trigger the exotic SFL states.
Moreover, for non-Hermitian ladders of fixed system size, the non-Hermitian skin modes can be conveniently tuned by simply varying the on-site potential $v$ from zero through weak nonzero values to strong values, driving the system from skin {states} through scale-free-localized to extended {states}.

\textcolor{blue}{\em Acknowledgments}-- L. W. is supported by the National Natural Science Foundation of China (Grant Nos. 12675020, 12147215, 11404199), the Fundamental Research Program of Shanxi Province, China (Grant Nos. 202603021210125, 1331KSC, 202203021211315 and 2015021012) and the Research Project Supported by Shanxi Scholarship Council of China (Grant No. 2024-004).
S. C. is supported by National Key Research and Development Program of China (Grant No. 2023YFA1406704) and the NSFC under Grants No. 12474287, No. 12547107, and No. T2121001.

\textcolor{blue}{\em Data Availability Statement}--Raw numerical data that support the findings of this study are available from the authors upon reasonable request.

%


\begin{thebibliography}{59}%
\makeatletter
\providecommand \@ifxundefined [1]{%
 \@ifx{#1\undefined}
}%
\providecommand \@ifnum [1]{%
 \ifnum #1\expandafter \@firstoftwo
 \else \expandafter \@secondoftwo
 \fi
}%
\providecommand \@ifx [1]{%
 \ifx #1\expandafter \@firstoftwo
 \else \expandafter \@secondoftwo
 \fi
}%
\providecommand \natexlab [1]{#1}%
\providecommand \enquote  [1]{``#1''}%
\providecommand \bibnamefont  [1]{#1}%
\providecommand \bibfnamefont [1]{#1}%
\providecommand \citenamefont [1]{#1}%
\providecommand \href@noop [0]{\@secondoftwo}%
\providecommand \href [0]{\begingroup \@sanitize@url \@href}%
\providecommand \@href[1]{\@@startlink{#1}\@@href}%
\providecommand \@@href[1]{\endgroup#1\@@endlink}%
\providecommand \@sanitize@url [0]{\catcode `\\12\catcode `\$12\catcode
  `\&12\catcode `\#12\catcode `\^12\catcode `\_12\catcode `\%12\relax}%
\providecommand \@@startlink[1]{}%
\providecommand \@@endlink[0]{}%
\providecommand \url  [0]{\begingroup\@sanitize@url \@url }%
\providecommand \@url [1]{\endgroup\@href {#1}{\urlprefix }}%
\providecommand \urlprefix  [0]{URL }%
\providecommand \Eprint [0]{\href }%
\providecommand \doibase [0]{https://doi.org/}%
\providecommand \selectlanguage [0]{\@gobble}%
\providecommand \bibinfo  [0]{\@secondoftwo}%
\providecommand \bibfield  [0]{\@secondoftwo}%
\providecommand \translation [1]{[#1]}%
\providecommand \BibitemOpen [0]{}%
\providecommand \bibitemStop [0]{}%
\providecommand \bibitemNoStop [0]{.\EOS\space}%
\providecommand \EOS [0]{\spacefactor3000\relax}%
\providecommand \BibitemShut  [1]{\csname bibitem#1\endcsname}%
\let\auto@bib@innerbib\@empty
\bibitem [{\citenamefont {Bender}\ and\ \citenamefont
  {Boettcher}(1998)}]{bender98}%
  \BibitemOpen
  \bibfield  {author} {\bibinfo {author} {\bibfnamefont {C.~M.}\ \bibnamefont
  {Bender}}\ and\ \bibinfo {author} {\bibfnamefont {S.}~\bibnamefont
  {Boettcher}},\ }\bibfield  {title} {\bibinfo {title} {Real spectra in
  non-hermitian hamiltonians having $\mathcal{PT}$ symmetry},\ }\href
  {https://doi.org/10.1103/PhysRevLett.80.5243} {\bibfield  {journal} {\bibinfo
   {journal} {Phys. Rev. Lett.}\ }\textbf {\bibinfo {volume} {80}},\ \bibinfo
  {pages} {5243} (\bibinfo {year} {1998})}\BibitemShut {NoStop}%
\bibitem [{\citenamefont {Bender}(2007)}]{RPP70947}%
  \BibitemOpen
  \bibfield  {author} {\bibinfo {author} {\bibfnamefont {C.~M.}\ \bibnamefont
  {Bender}},\ }\bibfield  {title} {\bibinfo {title} {Making sense of
  non-hermitian hamiltonians},\ }\href
  {https://doi.org/10.1088/0034-4885/70/6/R03} {\bibfield  {journal} {\bibinfo
  {journal} {Reports on Progress in Physics}\ }\textbf {\bibinfo {volume}
  {70}},\ \bibinfo {pages} {947} (\bibinfo {year} {2007})}\BibitemShut
  {NoStop}%
\bibitem [{\citenamefont {El-Ganainy}\ \emph {et~al.}(2018)\citenamefont
  {El-Ganainy}, \citenamefont {Makris}, \citenamefont {Khajavikhan},
  \citenamefont {Musslimani}, \citenamefont {Rotter},\ and\ \citenamefont
  {Christodoulides}}]{NP1411}%
  \BibitemOpen
  \bibfield  {author} {\bibinfo {author} {\bibfnamefont {R.}~\bibnamefont
  {El-Ganainy}}, \bibinfo {author} {\bibfnamefont {K.~G.}\ \bibnamefont
  {Makris}}, \bibinfo {author} {\bibfnamefont {M.}~\bibnamefont {Khajavikhan}},
  \bibinfo {author} {\bibfnamefont {Z.~H.}\ \bibnamefont {Musslimani}},
  \bibinfo {author} {\bibfnamefont {S.}~\bibnamefont {Rotter}},\ and\ \bibinfo
  {author} {\bibfnamefont {D.~N.}\ \bibnamefont {Christodoulides}},\ }\bibfield
   {title} {\bibinfo {title} {Non-hermitian physics and
  $\mathcal{P}\mathcal{T}$ symmetry},\ }\href
  {https://doi.org/10.1038/nphys4323} {\bibfield  {journal} {\bibinfo
  {journal} {Nature Physics}\ }\textbf {\bibinfo {volume} {14}},\ \bibinfo
  {pages} {11} (\bibinfo {year} {2018})}\BibitemShut {NoStop}%
\bibitem [{\citenamefont {Ashida}\ \emph {et~al.}(2020)\citenamefont {Ashida},
  \citenamefont {Gong},\ and\ \citenamefont {Ueda}}]{AP69249}%
  \BibitemOpen
  \bibfield  {author} {\bibinfo {author} {\bibfnamefont {Y.}~\bibnamefont
  {Ashida}}, \bibinfo {author} {\bibfnamefont {Z.}~\bibnamefont {Gong}},\ and\
  \bibinfo {author} {\bibfnamefont {M.}~\bibnamefont {Ueda}},\ }\bibfield
  {title} {\bibinfo {title} {Non-hermitian physics},\ }\href
  {https://doi.org/10.1080/00018732.2021.1876991} {\bibfield  {journal}
  {\bibinfo  {journal} {Advances in Physics}\ }\textbf {\bibinfo {volume}
  {69}},\ \bibinfo {pages} {249} (\bibinfo {year} {2020})},\ \Eprint
  {https://arxiv.org/abs/https://doi.org/10.1080/00018732.2021.1876991}
  {https://doi.org/10.1080/00018732.2021.1876991} \BibitemShut {NoStop}%
\bibitem [{\citenamefont {Yao}\ and\ \citenamefont
  {Wang}(2018)}]{prl121086803}%
  \BibitemOpen
  \bibfield  {author} {\bibinfo {author} {\bibfnamefont {S.}~\bibnamefont
  {Yao}}\ and\ \bibinfo {author} {\bibfnamefont {Z.}~\bibnamefont {Wang}},\
  }\bibfield  {title} {\bibinfo {title} {Edge states and topological invariants
  of non-hermitian systems},\ }\href
  {https://doi.org/10.1103/PhysRevLett.121.086803} {\bibfield  {journal}
  {\bibinfo  {journal} {Phys. Rev. Lett.}\ }\textbf {\bibinfo {volume} {121}},\
  \bibinfo {pages} {086803} (\bibinfo {year} {2018})}\BibitemShut {NoStop}%
\bibitem [{\citenamefont {Kunst}\ \emph {et~al.}(2018)\citenamefont {Kunst},
  \citenamefont {Edvardsson}, \citenamefont {Budich},\ and\ \citenamefont
  {Bergholtz}}]{prl121.026808}%
  \BibitemOpen
  \bibfield  {author} {\bibinfo {author} {\bibfnamefont {F.~K.}\ \bibnamefont
  {Kunst}}, \bibinfo {author} {\bibfnamefont {E.}~\bibnamefont {Edvardsson}},
  \bibinfo {author} {\bibfnamefont {J.~C.}\ \bibnamefont {Budich}},\ and\
  \bibinfo {author} {\bibfnamefont {E.~J.}\ \bibnamefont {Bergholtz}},\
  }\bibfield  {title} {\bibinfo {title} {Biorthogonal bulk-boundary
  correspondence in non-hermitian systems},\ }\href
  {https://doi.org/10.1103/PhysRevLett.121.026808} {\bibfield  {journal}
  {\bibinfo  {journal} {Phys. Rev. Lett.}\ }\textbf {\bibinfo {volume} {121}},\
  \bibinfo {pages} {026808} (\bibinfo {year} {2018})}\BibitemShut {NoStop}%
\bibitem [{\citenamefont {Xiong}(2018)}]{JPC2035043}%
  \BibitemOpen
  \bibfield  {author} {\bibinfo {author} {\bibfnamefont {Y.}~\bibnamefont
  {Xiong}},\ }\bibfield  {title} {\bibinfo {title} {Why does bulk boundary
  correspondence fail in some non-hermitian topological models},\ }\href
  {https://doi.org/10.1088/2399-6528/aab64a} {\bibfield  {journal} {\bibinfo
  {journal} {Journal of Physics Communications}\ }\textbf {\bibinfo {volume}
  {2}},\ \bibinfo {pages} {035043} (\bibinfo {year} {2018})}\BibitemShut
  {NoStop}%
\bibitem [{\citenamefont {Gong}\ \emph {et~al.}(2018)\citenamefont {Gong},
  \citenamefont {Ashida}, \citenamefont {Kawabata}, \citenamefont {Takasan},
  \citenamefont {Higashikawa},\ and\ \citenamefont {Ueda}}]{PRX8031079}%
  \BibitemOpen
  \bibfield  {author} {\bibinfo {author} {\bibfnamefont {Z.}~\bibnamefont
  {Gong}}, \bibinfo {author} {\bibfnamefont {Y.}~\bibnamefont {Ashida}},
  \bibinfo {author} {\bibfnamefont {K.}~\bibnamefont {Kawabata}}, \bibinfo
  {author} {\bibfnamefont {K.}~\bibnamefont {Takasan}}, \bibinfo {author}
  {\bibfnamefont {S.}~\bibnamefont {Higashikawa}},\ and\ \bibinfo {author}
  {\bibfnamefont {M.}~\bibnamefont {Ueda}},\ }\bibfield  {title} {\bibinfo
  {title} {Topological phases of non-hermitian systems},\ }\href
  {https://doi.org/10.1103/PhysRevX.8.031079} {\bibfield  {journal} {\bibinfo
  {journal} {Phys. Rev. X}\ }\textbf {\bibinfo {volume} {8}},\ \bibinfo {pages}
  {031079} (\bibinfo {year} {2018})}\BibitemShut {NoStop}%
\bibitem [{\citenamefont {Kawabata}\ \emph
  {et~al.}(2019{\natexlab{a}})\citenamefont {Kawabata}, \citenamefont
  {Shiozaki}, \citenamefont {Ueda},\ and\ \citenamefont {Sato}}]{PRX9041015}%
  \BibitemOpen
  \bibfield  {author} {\bibinfo {author} {\bibfnamefont {K.}~\bibnamefont
  {Kawabata}}, \bibinfo {author} {\bibfnamefont {K.}~\bibnamefont {Shiozaki}},
  \bibinfo {author} {\bibfnamefont {M.}~\bibnamefont {Ueda}},\ and\ \bibinfo
  {author} {\bibfnamefont {M.}~\bibnamefont {Sato}},\ }\bibfield  {title}
  {\bibinfo {title} {Symmetry and topology in non-hermitian physics},\ }\href
  {https://doi.org/10.1103/PhysRevX.9.041015} {\bibfield  {journal} {\bibinfo
  {journal} {Phys. Rev. X}\ }\textbf {\bibinfo {volume} {9}},\ \bibinfo {pages}
  {041015} (\bibinfo {year} {2019}{\natexlab{a}})}\BibitemShut {NoStop}%
\bibitem [{\citenamefont {Lee}\ and\ \citenamefont
  {Thomale}(2019)}]{PRB99201103}%
  \BibitemOpen
  \bibfield  {author} {\bibinfo {author} {\bibfnamefont {C.~H.}\ \bibnamefont
  {Lee}}\ and\ \bibinfo {author} {\bibfnamefont {R.}~\bibnamefont {Thomale}},\
  }\bibfield  {title} {\bibinfo {title} {Anatomy of skin modes and topology in
  non-hermitian systems},\ }\href {https://doi.org/10.1103/PhysRevB.99.201103}
  {\bibfield  {journal} {\bibinfo  {journal} {Phys. Rev. B}\ }\textbf {\bibinfo
  {volume} {99}},\ \bibinfo {pages} {201103} (\bibinfo {year}
  {2019})}\BibitemShut {NoStop}%
\bibitem [{\citenamefont {Yokomizo}\ and\ \citenamefont
  {Murakami}(2019)}]{PRL123066404}%
  \BibitemOpen
  \bibfield  {author} {\bibinfo {author} {\bibfnamefont {K.}~\bibnamefont
  {Yokomizo}}\ and\ \bibinfo {author} {\bibfnamefont {S.}~\bibnamefont
  {Murakami}},\ }\bibfield  {title} {\bibinfo {title} {Non-bloch band theory of
  non-hermitian systems},\ }\href
  {https://doi.org/10.1103/PhysRevLett.123.066404} {\bibfield  {journal}
  {\bibinfo  {journal} {Phys. Rev. Lett.}\ }\textbf {\bibinfo {volume} {123}},\
  \bibinfo {pages} {066404} (\bibinfo {year} {2019})}\BibitemShut {NoStop}%
\bibitem [{\citenamefont {Xiao}\ \emph {et~al.}(2020)\citenamefont {Xiao},
  \citenamefont {Deng}, \citenamefont {Wang}, \citenamefont {Zhu},
  \citenamefont {Wang}, \citenamefont {Yi},\ and\ \citenamefont
  {Xue}}]{NP16761}%
  \BibitemOpen
  \bibfield  {author} {\bibinfo {author} {\bibfnamefont {L.}~\bibnamefont
  {Xiao}}, \bibinfo {author} {\bibfnamefont {T.}~\bibnamefont {Deng}}, \bibinfo
  {author} {\bibfnamefont {K.}~\bibnamefont {Wang}}, \bibinfo {author}
  {\bibfnamefont {G.}~\bibnamefont {Zhu}}, \bibinfo {author} {\bibfnamefont
  {Z.}~\bibnamefont {Wang}}, \bibinfo {author} {\bibfnamefont {W.}~\bibnamefont
  {Yi}},\ and\ \bibinfo {author} {\bibfnamefont {P.}~\bibnamefont {Xue}},\
  }\bibfield  {title} {\bibinfo {title} {Non-hermitian bulk-boundary
  correspondence in quantum dynamics},\ }\href
  {https://doi.org/10.1038/s41567-020-0836-6} {\bibfield  {journal} {\bibinfo
  {journal} {Nature Physics}\ }\textbf {\bibinfo {volume} {16}},\ \bibinfo
  {pages} {761} (\bibinfo {year} {2020})}\BibitemShut {NoStop}%
\bibitem [{\citenamefont {Zhang}\ \emph {et~al.}(2020)\citenamefont {Zhang},
  \citenamefont {Yang},\ and\ \citenamefont {Fang}}]{PRL125126402}%
  \BibitemOpen
  \bibfield  {author} {\bibinfo {author} {\bibfnamefont {K.}~\bibnamefont
  {Zhang}}, \bibinfo {author} {\bibfnamefont {Z.}~\bibnamefont {Yang}},\ and\
  \bibinfo {author} {\bibfnamefont {C.}~\bibnamefont {Fang}},\ }\bibfield
  {title} {\bibinfo {title} {Correspondence between winding numbers and skin
  modes in non-hermitian systems},\ }\href
  {https://doi.org/10.1103/PhysRevLett.125.126402} {\bibfield  {journal}
  {\bibinfo  {journal} {Phys. Rev. Lett.}\ }\textbf {\bibinfo {volume} {125}},\
  \bibinfo {pages} {126402} (\bibinfo {year} {2020})}\BibitemShut {NoStop}%
\bibitem [{\citenamefont {Okuma}\ \emph {et~al.}(2020)\citenamefont {Okuma},
  \citenamefont {Kawabata}, \citenamefont {Shiozaki},\ and\ \citenamefont
  {Sato}}]{PRL124086801}%
  \BibitemOpen
  \bibfield  {author} {\bibinfo {author} {\bibfnamefont {N.}~\bibnamefont
  {Okuma}}, \bibinfo {author} {\bibfnamefont {K.}~\bibnamefont {Kawabata}},
  \bibinfo {author} {\bibfnamefont {K.}~\bibnamefont {Shiozaki}},\ and\
  \bibinfo {author} {\bibfnamefont {M.}~\bibnamefont {Sato}},\ }\bibfield
  {title} {\bibinfo {title} {Topological origin of non-hermitian skin
  effects},\ }\href {https://doi.org/10.1103/PhysRevLett.124.086801} {\bibfield
   {journal} {\bibinfo  {journal} {Phys. Rev. Lett.}\ }\textbf {\bibinfo
  {volume} {124}},\ \bibinfo {pages} {086801} (\bibinfo {year}
  {2020})}\BibitemShut {NoStop}%
\bibitem [{\citenamefont {Wang}\ \emph {et~al.}(2021)\citenamefont {Wang},
  \citenamefont {Liu},\ and\ \citenamefont {Zhang}}]{CPB30020506}%
  \BibitemOpen
  \bibfield  {author} {\bibinfo {author} {\bibfnamefont {L.}~\bibnamefont
  {Wang}}, \bibinfo {author} {\bibfnamefont {Q.}~\bibnamefont {Liu}},\ and\
  \bibinfo {author} {\bibfnamefont {Y.}~\bibnamefont {Zhang}},\ }\bibfield
  {title} {\bibinfo {title} {Quantum dynamics on a lossy non-hermitian
  lattice},\ }\href {https://doi.org/10.1088/1674-1056/abd765} {\bibfield
  {journal} {\bibinfo  {journal} {Chinese Physics B}\ }\textbf {\bibinfo
  {volume} {30}},\ \bibinfo {pages} {020506} (\bibinfo {year}
  {2021})}\BibitemShut {NoStop}%
\bibitem [{\citenamefont {Xue}\ \emph {et~al.}(2022)\citenamefont {Xue},
  \citenamefont {Hu}, \citenamefont {Song},\ and\ \citenamefont
  {Wang}}]{prl128120401}%
  \BibitemOpen
  \bibfield  {author} {\bibinfo {author} {\bibfnamefont {W.-T.}\ \bibnamefont
  {Xue}}, \bibinfo {author} {\bibfnamefont {Y.-M.}\ \bibnamefont {Hu}},
  \bibinfo {author} {\bibfnamefont {F.}~\bibnamefont {Song}},\ and\ \bibinfo
  {author} {\bibfnamefont {Z.}~\bibnamefont {Wang}},\ }\bibfield  {title}
  {\bibinfo {title} {Non-hermitian edge burst},\ }\href
  {https://doi.org/10.1103/PhysRevLett.128.120401} {\bibfield  {journal}
  {\bibinfo  {journal} {Phys. Rev. Lett.}\ }\textbf {\bibinfo {volume} {128}},\
  \bibinfo {pages} {120401} (\bibinfo {year} {2022})}\BibitemShut {NoStop}%
\bibitem [{\citenamefont {Borgnia}\ \emph {et~al.}(2020)\citenamefont
  {Borgnia}, \citenamefont {Kruchkov},\ and\ \citenamefont
  {Slager}}]{PRL124056802}%
  \BibitemOpen
  \bibfield  {author} {\bibinfo {author} {\bibfnamefont {D.~S.}\ \bibnamefont
  {Borgnia}}, \bibinfo {author} {\bibfnamefont {A.~J.}\ \bibnamefont
  {Kruchkov}},\ and\ \bibinfo {author} {\bibfnamefont {R.-J.}\ \bibnamefont
  {Slager}},\ }\bibfield  {title} {\bibinfo {title} {Non-hermitian boundary
  modes and topology},\ }\href {https://doi.org/10.1103/PhysRevLett.124.056802}
  {\bibfield  {journal} {\bibinfo  {journal} {Phys. Rev. Lett.}\ }\textbf
  {\bibinfo {volume} {124}},\ \bibinfo {pages} {056802} (\bibinfo {year}
  {2020})}\BibitemShut {NoStop}%
\bibitem [{\citenamefont {Yang}\ \emph {et~al.}(2020)\citenamefont {Yang},
  \citenamefont {Zhang}, \citenamefont {Fang},\ and\ \citenamefont
  {Hu}}]{PRL125226402}%
  \BibitemOpen
  \bibfield  {author} {\bibinfo {author} {\bibfnamefont {Z.}~\bibnamefont
  {Yang}}, \bibinfo {author} {\bibfnamefont {K.}~\bibnamefont {Zhang}},
  \bibinfo {author} {\bibfnamefont {C.}~\bibnamefont {Fang}},\ and\ \bibinfo
  {author} {\bibfnamefont {J.}~\bibnamefont {Hu}},\ }\bibfield  {title}
  {\bibinfo {title} {Non-hermitian bulk-boundary correspondence and auxiliary
  generalized brillouin zone theory},\ }\href
  {https://doi.org/10.1103/PhysRevLett.125.226402} {\bibfield  {journal}
  {\bibinfo  {journal} {Phys. Rev. Lett.}\ }\textbf {\bibinfo {volume} {125}},\
  \bibinfo {pages} {226402} (\bibinfo {year} {2020})}\BibitemShut {NoStop}%
\bibitem [{\citenamefont {Guo}\ \emph {et~al.}(2021)\citenamefont {Guo},
  \citenamefont {Liu}, \citenamefont {Zhao}, \citenamefont {Liu},\ and\
  \citenamefont {Chen}}]{PRL127116801}%
  \BibitemOpen
  \bibfield  {author} {\bibinfo {author} {\bibfnamefont {C.-X.}\ \bibnamefont
  {Guo}}, \bibinfo {author} {\bibfnamefont {C.-H.}\ \bibnamefont {Liu}},
  \bibinfo {author} {\bibfnamefont {X.-M.}\ \bibnamefont {Zhao}}, \bibinfo
  {author} {\bibfnamefont {Y.}~\bibnamefont {Liu}},\ and\ \bibinfo {author}
  {\bibfnamefont {S.}~\bibnamefont {Chen}},\ }\bibfield  {title} {\bibinfo
  {title} {Exact solution of non-hermitian systems with generalized boundary
  conditions: Size-dependent boundary effect and fragility of the skin
  effect},\ }\href {https://doi.org/10.1103/PhysRevLett.127.116801} {\bibfield
  {journal} {\bibinfo  {journal} {Phys. Rev. Lett.}\ }\textbf {\bibinfo
  {volume} {127}},\ \bibinfo {pages} {116801} (\bibinfo {year}
  {2021})}\BibitemShut {NoStop}%
\bibitem [{\citenamefont {Li}\ \emph {et~al.}(2020)\citenamefont {Li},
  \citenamefont {Lee}, \citenamefont {Mu},\ and\ \citenamefont
  {Gong}}]{NC115491}%
  \BibitemOpen
  \bibfield  {author} {\bibinfo {author} {\bibfnamefont {L.}~\bibnamefont
  {Li}}, \bibinfo {author} {\bibfnamefont {C.~H.}\ \bibnamefont {Lee}},
  \bibinfo {author} {\bibfnamefont {S.}~\bibnamefont {Mu}},\ and\ \bibinfo
  {author} {\bibfnamefont {J.}~\bibnamefont {Gong}},\ }\bibfield  {title}
  {\bibinfo {title} {Critical non-hermitian skin effect},\ }\href
  {https://doi.org/10.1038/s41467-020-18917-4} {\bibfield  {journal} {\bibinfo
  {journal} {Nature Communications}\ }\textbf {\bibinfo {volume} {11}},\
  \bibinfo {pages} {5491} (\bibinfo {year} {2020})}\BibitemShut {NoStop}%
\bibitem [{\citenamefont {Wang}\ \emph
  {et~al.}(2024{\natexlab{a}})\citenamefont {Wang}, \citenamefont {Wang},\ and\
  \citenamefont {Chen}}]{wang2024MEprb}%
  \BibitemOpen
  \bibfield  {author} {\bibinfo {author} {\bibfnamefont {L.}~\bibnamefont
  {Wang}}, \bibinfo {author} {\bibfnamefont {Z.}~\bibnamefont {Wang}},\ and\
  \bibinfo {author} {\bibfnamefont {S.}~\bibnamefont {Chen}},\ }\bibfield
  {title} {\bibinfo {title} {Non-hermitian butterfly spectra in a family of
  quasiperiodic lattices},\ }\href
  {https://doi.org/10.1103/PhysRevB.110.L060201} {\bibfield  {journal}
  {\bibinfo  {journal} {Phys. Rev. B}\ }\textbf {\bibinfo {volume} {110}},\
  \bibinfo {pages} {L060201} (\bibinfo {year}
  {2024}{\natexlab{a}})}\BibitemShut {NoStop}%
\bibitem [{\citenamefont {Bergholtz}\ \emph {et~al.}(2021)\citenamefont
  {Bergholtz}, \citenamefont {Budich},\ and\ \citenamefont
  {Kunst}}]{RMP93015005}%
  \BibitemOpen
  \bibfield  {author} {\bibinfo {author} {\bibfnamefont {E.~J.}\ \bibnamefont
  {Bergholtz}}, \bibinfo {author} {\bibfnamefont {J.~C.}\ \bibnamefont
  {Budich}},\ and\ \bibinfo {author} {\bibfnamefont {F.~K.}\ \bibnamefont
  {Kunst}},\ }\bibfield  {title} {\bibinfo {title} {Exceptional topology of
  non-hermitian systems},\ }\href
  {https://doi.org/10.1103/RevModPhys.93.015005} {\bibfield  {journal}
  {\bibinfo  {journal} {Rev. Mod. Phys.}\ }\textbf {\bibinfo {volume} {93}},\
  \bibinfo {pages} {015005} (\bibinfo {year} {2021})}\BibitemShut {NoStop}%
\bibitem [{\citenamefont {Kawabata}\ \emph {et~al.}(2023)\citenamefont
  {Kawabata}, \citenamefont {Numasawa},\ and\ \citenamefont
  {Ryu}}]{PRX13021007}%
  \BibitemOpen
  \bibfield  {author} {\bibinfo {author} {\bibfnamefont {K.}~\bibnamefont
  {Kawabata}}, \bibinfo {author} {\bibfnamefont {T.}~\bibnamefont {Numasawa}},\
  and\ \bibinfo {author} {\bibfnamefont {S.}~\bibnamefont {Ryu}},\ }\bibfield
  {title} {\bibinfo {title} {Entanglement phase transition induced by the
  non-hermitian skin effect},\ }\href
  {https://doi.org/10.1103/PhysRevX.13.021007} {\bibfield  {journal} {\bibinfo
  {journal} {Phys. Rev. X}\ }\textbf {\bibinfo {volume} {13}},\ \bibinfo
  {pages} {021007} (\bibinfo {year} {2023})}\BibitemShut {NoStop}%
\bibitem [{\citenamefont {Wang}\ \emph
  {et~al.}(2024{\natexlab{b}})\citenamefont {Wang}, \citenamefont {Liu},
  \citenamefont {Wang},\ and\ \citenamefont {Chen}}]{flagellateprb}%
  \BibitemOpen
  \bibfield  {author} {\bibinfo {author} {\bibfnamefont {L.}~\bibnamefont
  {Wang}}, \bibinfo {author} {\bibfnamefont {J.}~\bibnamefont {Liu}}, \bibinfo
  {author} {\bibfnamefont {Z.}~\bibnamefont {Wang}},\ and\ \bibinfo {author}
  {\bibfnamefont {S.}~\bibnamefont {Chen}},\ }\bibfield  {title} {\bibinfo
  {title} {Exact complex mobility edges and flagellate-like spectra for
  non-hermitian quasicrystals with exponential hoppings},\ }\href
  {https://doi.org/10.1103/PhysRevB.110.144205} {\bibfield  {journal} {\bibinfo
   {journal} {Phys. Rev. B}\ }\textbf {\bibinfo {volume} {110}},\ \bibinfo
  {pages} {144205} (\bibinfo {year} {2024}{\natexlab{b}})}\BibitemShut
  {NoStop}%
\bibitem [{\citenamefont {Miri}\ and\ \citenamefont
  {Al{\`u}}(2019)}]{miri2019exceptional}%
  \BibitemOpen
  \bibfield  {author} {\bibinfo {author} {\bibfnamefont {M.~A.}\ \bibnamefont
  {Miri}}\ and\ \bibinfo {author} {\bibfnamefont {A.}~\bibnamefont {Al{\`u}}},\
  }\bibfield  {title} {\bibinfo {title} {Exceptional points in optics and
  photonics},\ }\href {https://doi.org/10.1126/science.aar7709} {\bibfield
  {journal} {\bibinfo  {journal} {Science}\ }\textbf {\bibinfo {volume}
  {363}},\ \bibinfo {pages} {eaar7709} (\bibinfo {year} {2019})}\BibitemShut
  {NoStop}%
\bibitem [{\citenamefont {Weidemann}\ \emph {et~al.}(2020)\citenamefont
  {Weidemann}, \citenamefont {Kremer}, \citenamefont {Helbig}, \citenamefont
  {Hofmann}, \citenamefont {Stegmaier}, \citenamefont {Greiter}, \citenamefont
  {Thomale},\ and\ \citenamefont {Szameit}}]{weidemann2020topological}%
  \BibitemOpen
  \bibfield  {author} {\bibinfo {author} {\bibfnamefont {S.}~\bibnamefont
  {Weidemann}}, \bibinfo {author} {\bibfnamefont {M.}~\bibnamefont {Kremer}},
  \bibinfo {author} {\bibfnamefont {T.}~\bibnamefont {Helbig}}, \bibinfo
  {author} {\bibfnamefont {T.}~\bibnamefont {Hofmann}}, \bibinfo {author}
  {\bibfnamefont {A.}~\bibnamefont {Stegmaier}}, \bibinfo {author}
  {\bibfnamefont {M.}~\bibnamefont {Greiter}}, \bibinfo {author} {\bibfnamefont
  {R.}~\bibnamefont {Thomale}},\ and\ \bibinfo {author} {\bibfnamefont
  {A.}~\bibnamefont {Szameit}},\ }\bibfield  {title} {\bibinfo {title}
  {Topological funneling of light},\ }\href
  {https://doi.org/10.1126/science.aaz8727} {\bibfield  {journal} {\bibinfo
  {journal} {Science}\ }\textbf {\bibinfo {volume} {368}},\ \bibinfo {pages}
  {311} (\bibinfo {year} {2020})}\BibitemShut {NoStop}%
\bibitem [{\citenamefont {Zhu}\ \emph {et~al.}(2014)\citenamefont {Zhu},
  \citenamefont {Ramezani}, \citenamefont {Shi}, \citenamefont {Zhu},\ and\
  \citenamefont {Zhang}}]{zhu2014pt}%
  \BibitemOpen
  \bibfield  {author} {\bibinfo {author} {\bibfnamefont {X.}~\bibnamefont
  {Zhu}}, \bibinfo {author} {\bibfnamefont {H.}~\bibnamefont {Ramezani}},
  \bibinfo {author} {\bibfnamefont {C.}~\bibnamefont {Shi}}, \bibinfo {author}
  {\bibfnamefont {J.}~\bibnamefont {Zhu}},\ and\ \bibinfo {author}
  {\bibfnamefont {X.}~\bibnamefont {Zhang}},\ }\bibfield  {title} {\bibinfo
  {title} {Pt-symmetric acoustics},\ }\href
  {https://doi.org/10.1103/PhysRevX.4.031042} {\bibfield  {journal} {\bibinfo
  {journal} {Phys. Rev. X}\ }\textbf {\bibinfo {volume} {4}},\ \bibinfo {pages}
  {031042} (\bibinfo {year} {2014})}\BibitemShut {NoStop}%
\bibitem [{\citenamefont {Hofmann}\ \emph {et~al.}(2020)\citenamefont
  {Hofmann}, \citenamefont {Helbig}, \citenamefont {Schindler}, \citenamefont
  {Salgo}, \citenamefont {Brzezi{\'n}ska}, \citenamefont {Greiter},
  \citenamefont {Kiessling}, \citenamefont {Wolf}, \citenamefont {Vollhardt},
  \citenamefont {Kabash}, \citenamefont {Lee}, \citenamefont
  {Bilu{\v{s}}i{\'c}}, \citenamefont {Thomale},\ and\ \citenamefont
  {Neupert}}]{hofmann2020reciprocal}%
  \BibitemOpen
  \bibfield  {author} {\bibinfo {author} {\bibfnamefont {T.}~\bibnamefont
  {Hofmann}}, \bibinfo {author} {\bibfnamefont {T.}~\bibnamefont {Helbig}},
  \bibinfo {author} {\bibfnamefont {F.}~\bibnamefont {Schindler}}, \bibinfo
  {author} {\bibfnamefont {N.}~\bibnamefont {Salgo}}, \bibinfo {author}
  {\bibfnamefont {M.}~\bibnamefont {Brzezi{\'n}ska}}, \bibinfo {author}
  {\bibfnamefont {M.}~\bibnamefont {Greiter}}, \bibinfo {author} {\bibfnamefont
  {T.}~\bibnamefont {Kiessling}}, \bibinfo {author} {\bibfnamefont
  {D.}~\bibnamefont {Wolf}}, \bibinfo {author} {\bibfnamefont {A.}~\bibnamefont
  {Vollhardt}}, \bibinfo {author} {\bibfnamefont {A.}~\bibnamefont {Kabash}},
  \bibinfo {author} {\bibfnamefont {C.~H.}\ \bibnamefont {Lee}}, \bibinfo
  {author} {\bibfnamefont {A.}~\bibnamefont {Bilu{\v{s}}i{\'c}}}, \bibinfo
  {author} {\bibfnamefont {R.}~\bibnamefont {Thomale}},\ and\ \bibinfo {author}
  {\bibfnamefont {T.}~\bibnamefont {Neupert}},\ }\bibfield  {title} {\bibinfo
  {title} {Reciprocal skin effect and its realization in a topolectrical
  circuit},\ }\href {https://doi.org/10.1103/PhysRevResearch.2.023265}
  {\bibfield  {journal} {\bibinfo  {journal} {Phys. Rev. Research}\ }\textbf
  {\bibinfo {volume} {2}},\ \bibinfo {pages} {023265} (\bibinfo {year}
  {2020})}\BibitemShut {NoStop}%
\bibitem [{\citenamefont {Ghatak}\ \emph {et~al.}(2020)\citenamefont {Ghatak},
  \citenamefont {Brandenbourger}, \citenamefont {van Wezel},\ and\
  \citenamefont {Coulais}}]{ghatak2020observation}%
  \BibitemOpen
  \bibfield  {author} {\bibinfo {author} {\bibfnamefont {A.}~\bibnamefont
  {Ghatak}}, \bibinfo {author} {\bibfnamefont {M.}~\bibnamefont
  {Brandenbourger}}, \bibinfo {author} {\bibfnamefont {J.}~\bibnamefont {van
  Wezel}},\ and\ \bibinfo {author} {\bibfnamefont {C.}~\bibnamefont
  {Coulais}},\ }\bibfield  {title} {\bibinfo {title} {Observation of
  non-hermitian topology and its bulk-edge correspondence in an active
  mechanical metamaterial},\ }\href {https://doi.org/10.1073/pnas.2010580117}
  {\bibfield  {journal} {\bibinfo  {journal} {Proc. Natl. Acad. Sci. U.S.A.}\
  }\textbf {\bibinfo {volume} {117}},\ \bibinfo {pages} {29561} (\bibinfo
  {year} {2020})}\BibitemShut {NoStop}%
\bibitem [{\citenamefont {Zhang}\ \emph {et~al.}(2022)\citenamefont {Zhang},
  \citenamefont {Yang},\ and\ \citenamefont {Fang}}]{Zhang2022}%
  \BibitemOpen
  \bibfield  {author} {\bibinfo {author} {\bibfnamefont {K.}~\bibnamefont
  {Zhang}}, \bibinfo {author} {\bibfnamefont {Z.}~\bibnamefont {Yang}},\ and\
  \bibinfo {author} {\bibfnamefont {C.}~\bibnamefont {Fang}},\ }\bibfield
  {title} {\bibinfo {title} {Universal non-hermitian skin effect in two and
  higher dimensions},\ }\href {https://doi.org/10.1038/s41467-022-30161-6}
  {\bibfield  {journal} {\bibinfo  {journal} {Nature Communications}\ }\textbf
  {\bibinfo {volume} {13}},\ \bibinfo {pages} {2496} (\bibinfo {year}
  {2022})}\BibitemShut {NoStop}%
\bibitem [{\citenamefont {Manna}\ and\ \citenamefont {Roy}(2023)}]{Manna2023}%
  \BibitemOpen
  \bibfield  {author} {\bibinfo {author} {\bibfnamefont {S.}~\bibnamefont
  {Manna}}\ and\ \bibinfo {author} {\bibfnamefont {B.}~\bibnamefont {Roy}},\
  }\bibfield  {title} {\bibinfo {title} {Inner skin effects on non-hermitian
  topological fractals},\ }\href {https://doi.org/10.1038/s42005-023-01130-2}
  {\bibfield  {journal} {\bibinfo  {journal} {Communications Physics}\ }\textbf
  {\bibinfo {volume} {6}},\ \bibinfo {pages} {10} (\bibinfo {year}
  {2023})}\BibitemShut {NoStop}%
\bibitem [{\citenamefont {Halder}\ \emph {et~al.}(2024)\citenamefont {Halder},
  \citenamefont {Thomale},\ and\ \citenamefont {Basu}}]{PhysRevB.109.115407}%
  \BibitemOpen
  \bibfield  {author} {\bibinfo {author} {\bibfnamefont {D.}~\bibnamefont
  {Halder}}, \bibinfo {author} {\bibfnamefont {R.}~\bibnamefont {Thomale}},\
  and\ \bibinfo {author} {\bibfnamefont {S.}~\bibnamefont {Basu}},\ }\bibfield
  {title} {\bibinfo {title} {Circuit realization of a two-orbital non-hermitian
  tight-binding chain},\ }\href {https://doi.org/10.1103/PhysRevB.109.115407}
  {\bibfield  {journal} {\bibinfo  {journal} {Phys. Rev. B}\ }\textbf {\bibinfo
  {volume} {109}},\ \bibinfo {pages} {115407} (\bibinfo {year}
  {2024})}\BibitemShut {NoStop}%
\bibitem [{\citenamefont {{\"O}zdemir}\ \emph {et~al.}(2019)\citenamefont
  {{\"O}zdemir}, \citenamefont {Rotter}, \citenamefont {Nori},\ and\
  \citenamefont {Yang}}]{Ozdemir2019}%
  \BibitemOpen
  \bibfield  {author} {\bibinfo {author} {\bibfnamefont {{\c{S}}.~K.}\
  \bibnamefont {{\"O}zdemir}}, \bibinfo {author} {\bibfnamefont
  {S.}~\bibnamefont {Rotter}}, \bibinfo {author} {\bibfnamefont
  {F.}~\bibnamefont {Nori}},\ and\ \bibinfo {author} {\bibfnamefont
  {L.}~\bibnamefont {Yang}},\ }\bibfield  {title} {\bibinfo {title}
  {Parity--time symmetry and exceptional points in photonics},\ }\href
  {https://doi.org/10.1038/s41563-019-0304-9} {\bibfield  {journal} {\bibinfo
  {journal} {Nature Materials}\ }\textbf {\bibinfo {volume} {18}},\ \bibinfo
  {pages} {783} (\bibinfo {year} {2019})}\BibitemShut {NoStop}%
\bibitem [{\citenamefont {Wiersig}(2020)}]{Li18}%
  \BibitemOpen
  \bibfield  {author} {\bibinfo {author} {\bibfnamefont {J.}~\bibnamefont
  {Wiersig}},\ }\bibfield  {title} {\bibinfo {title} {Review of exceptional
  point-based sensors},\ }\href
  {https://www.researching.cn/articles/OJ8ae28fa0aa418bb5} {\bibfield
  {journal} {\bibinfo  {journal} {Photonics Research}\ }\textbf {\bibinfo
  {volume} {8}},\ \bibinfo {pages} {1457} (\bibinfo {year} {2020})}\BibitemShut
  {NoStop}%
\bibitem [{\citenamefont {Parto}\ \emph {et~al.}(2021)\citenamefont {Parto},
  \citenamefont {Liu}, \citenamefont {Bahari}, \citenamefont {Khajavikhan},\
  and\ \citenamefont {Christodoulides}}]{Parto}%
  \BibitemOpen
  \bibfield  {author} {\bibinfo {author} {\bibfnamefont {M.}~\bibnamefont
  {Parto}}, \bibinfo {author} {\bibfnamefont {Y.~G.~N.}\ \bibnamefont {Liu}},
  \bibinfo {author} {\bibfnamefont {B.}~\bibnamefont {Bahari}}, \bibinfo
  {author} {\bibfnamefont {M.}~\bibnamefont {Khajavikhan}},\ and\ \bibinfo
  {author} {\bibfnamefont {D.~N.}\ \bibnamefont {Christodoulides}},\ }\bibfield
   {title} {\bibinfo {title} {Non-hermitian and topological photonics: optics
  at an exceptional point},\ }\href
  {https://doi.org/doi:10.1515/nanoph-2020-0434} {\bibfield  {journal}
  {\bibinfo  {journal} {Nanophotonics}\ }\textbf {\bibinfo {volume} {10}},\
  \bibinfo {pages} {403} (\bibinfo {year} {2021})}\BibitemShut {NoStop}%
\bibitem [{\citenamefont {Kawabata}\ \emph
  {et~al.}(2019{\natexlab{b}})\citenamefont {Kawabata}, \citenamefont
  {Bessho},\ and\ \citenamefont {Sato}}]{PhysRevLett.123.066405}%
  \BibitemOpen
  \bibfield  {author} {\bibinfo {author} {\bibfnamefont {K.}~\bibnamefont
  {Kawabata}}, \bibinfo {author} {\bibfnamefont {T.}~\bibnamefont {Bessho}},\
  and\ \bibinfo {author} {\bibfnamefont {M.}~\bibnamefont {Sato}},\ }\bibfield
  {title} {\bibinfo {title} {Classification of exceptional points and
  non-hermitian topological semimetals},\ }\href
  {https://doi.org/10.1103/PhysRevLett.123.066405} {\bibfield  {journal}
  {\bibinfo  {journal} {Phys. Rev. Lett.}\ }\textbf {\bibinfo {volume} {123}},\
  \bibinfo {pages} {066405} (\bibinfo {year} {2019}{\natexlab{b}})}\BibitemShut
  {NoStop}%
\bibitem [{\citenamefont {Sen}\ and\ \citenamefont
  {Yuce}(2025)}]{PhysRevB.111.174305}%
  \BibitemOpen
  \bibfield  {author} {\bibinfo {author} {\bibfnamefont {G.}~\bibnamefont
  {Sen}}\ and\ \bibinfo {author} {\bibfnamefont {C.}~\bibnamefont {Yuce}},\
  }\bibfield  {title} {\bibinfo {title} {Edge burst effect and scale-free
  localization},\ }\href {https://doi.org/10.1103/PhysRevB.111.174305}
  {\bibfield  {journal} {\bibinfo  {journal} {Phys. Rev. B}\ }\textbf {\bibinfo
  {volume} {111}},\ \bibinfo {pages} {174305} (\bibinfo {year}
  {2025})}\BibitemShut {NoStop}%
\bibitem [{\citenamefont {Rudner}\ and\ \citenamefont
  {Levitov}(2009)}]{rudner2009topological}%
  \BibitemOpen
  \bibfield  {author} {\bibinfo {author} {\bibfnamefont {M.~S.}\ \bibnamefont
  {Rudner}}\ and\ \bibinfo {author} {\bibfnamefont {L.~S.}\ \bibnamefont
  {Levitov}},\ }\bibfield  {title} {\bibinfo {title} {Topological transition in
  a non-hermitian quantum walk},\ }\href
  {https://doi.org/10.1103/PhysRevLett.102.065703} {\bibfield  {journal}
  {\bibinfo  {journal} {Phys. Rev. Lett.}\ }\textbf {\bibinfo {volume} {102}},\
  \bibinfo {pages} {065703} (\bibinfo {year} {2009})}\BibitemShut {NoStop}%
\bibitem [{\citenamefont {Li}\ and\ \citenamefont {Li}(2024)}]{li2024ringprb}%
  \BibitemOpen
  \bibfield  {author} {\bibinfo {author} {\bibfnamefont {S.-Z.}\ \bibnamefont
  {Li}}\ and\ \bibinfo {author} {\bibfnamefont {Z.}~\bibnamefont {Li}},\
  }\bibfield  {title} {\bibinfo {title} {Ring structure in the complex plane: A
  fingerprint of a non-hermitian mobility edge},\ }\href
  {https://doi.org/10.1103/PhysRevB.110.L041102} {\bibfield  {journal}
  {\bibinfo  {journal} {Phys. Rev. B}\ }\textbf {\bibinfo {volume} {110}},\
  \bibinfo {pages} {L041102} (\bibinfo {year} {2024})}\BibitemShut {NoStop}%
\bibitem [{\citenamefont {Li}\ \emph {et~al.}(2021)\citenamefont {Li},
  \citenamefont {Lee},\ and\ \citenamefont {Gong}}]{li2021impurity}%
  \BibitemOpen
  \bibfield  {author} {\bibinfo {author} {\bibfnamefont {L.}~\bibnamefont
  {Li}}, \bibinfo {author} {\bibfnamefont {C.~H.}\ \bibnamefont {Lee}},\ and\
  \bibinfo {author} {\bibfnamefont {J.}~\bibnamefont {Gong}},\ }\bibfield
  {title} {\bibinfo {title} {Impurity induced scale-free localization},\ }\href
  {https://doi.org/10.1038/s42005-021-00542-4} {\bibfield  {journal} {\bibinfo
  {journal} {Communications Physics}\ }\textbf {\bibinfo {volume} {4}},\
  \bibinfo {pages} {42} (\bibinfo {year} {2021})}\BibitemShut {NoStop}%
\bibitem [{\citenamefont {Yokomizo}\ and\ \citenamefont
  {Murakami}(2021)}]{yokomizo2021scaling}%
  \BibitemOpen
  \bibfield  {author} {\bibinfo {author} {\bibfnamefont {K.}~\bibnamefont
  {Yokomizo}}\ and\ \bibinfo {author} {\bibfnamefont {S.}~\bibnamefont
  {Murakami}},\ }\bibfield  {title} {\bibinfo {title} {Scaling rule for the
  critical non-hermitian skin effect},\ }\href
  {https://doi.org/10.1103/PhysRevB.104.165117} {\bibfield  {journal} {\bibinfo
   {journal} {Phys. Rev. B}\ }\textbf {\bibinfo {volume} {104}},\ \bibinfo
  {pages} {165117} (\bibinfo {year} {2021})}\BibitemShut {NoStop}%
\bibitem [{\citenamefont {Okuma}\ and\ \citenamefont {Sato}(2019)}]{Okuma2019}%
  \BibitemOpen
  \bibfield  {author} {\bibinfo {author} {\bibfnamefont {N.}~\bibnamefont
  {Okuma}}\ and\ \bibinfo {author} {\bibfnamefont {M.}~\bibnamefont {Sato}},\
  }\bibfield  {title} {\bibinfo {title} {Topological phase transition driven by
  infinitesimal instability: Majorana fermions in non-hermitian spintronics},\
  }\href {https://doi.org/10.1103/PhysRevLett.123.097701} {\bibfield  {journal}
  {\bibinfo  {journal} {Phys. Rev. Lett.}\ }\textbf {\bibinfo {volume} {123}},\
  \bibinfo {pages} {097701} (\bibinfo {year} {2019})}\BibitemShut {NoStop}%
\bibitem [{\citenamefont {Hatano}\ and\ \citenamefont {Nelson}(1996)}]{HN}%
  \BibitemOpen
  \bibfield  {author} {\bibinfo {author} {\bibfnamefont {N.}~\bibnamefont
  {Hatano}}\ and\ \bibinfo {author} {\bibfnamefont {D.~R.}\ \bibnamefont
  {Nelson}},\ }\bibfield  {title} {\bibinfo {title} {Localization transitions
  in non-hermitian quantum mechanics},\ }\href
  {https://doi.org/10.1103/PhysRevLett.77.570} {\bibfield  {journal} {\bibinfo
  {journal} {Phys. Rev. Lett.}\ }\textbf {\bibinfo {volume} {77}},\ \bibinfo
  {pages} {570} (\bibinfo {year} {1996})}\BibitemShut {NoStop}%
\bibitem [{\citenamefont {Qin}\ \emph {et~al.}(2023)\citenamefont {Qin},
  \citenamefont {Ma}, \citenamefont {Shen},\ and\ \citenamefont
  {Lee}}]{qin2023universal}%
  \BibitemOpen
  \bibfield  {author} {\bibinfo {author} {\bibfnamefont {F.}~\bibnamefont
  {Qin}}, \bibinfo {author} {\bibfnamefont {Y.}~\bibnamefont {Ma}}, \bibinfo
  {author} {\bibfnamefont {R.}~\bibnamefont {Shen}},\ and\ \bibinfo {author}
  {\bibfnamefont {C.~H.}\ \bibnamefont {Lee}},\ }\bibfield  {title} {\bibinfo
  {title} {Universal competitive spectral scaling from the critical
  non-hermitian skin effect},\ }\href
  {https://doi.org/10.1103/PhysRevB.107.155430} {\bibfield  {journal} {\bibinfo
   {journal} {Phys. Rev. B}\ }\textbf {\bibinfo {volume} {107}},\ \bibinfo
  {pages} {155430} (\bibinfo {year} {2023})}\BibitemShut {NoStop}%
\bibitem [{\citenamefont {Guo}\ \emph {et~al.}(2023)\citenamefont {Guo},
  \citenamefont {Wang}, \citenamefont {Hu},\ and\ \citenamefont
  {Chen}}]{PhysRevB.107.134121}%
  \BibitemOpen
  \bibfield  {author} {\bibinfo {author} {\bibfnamefont {C.-X.}\ \bibnamefont
  {Guo}}, \bibinfo {author} {\bibfnamefont {X.}~\bibnamefont {Wang}}, \bibinfo
  {author} {\bibfnamefont {H.}~\bibnamefont {Hu}},\ and\ \bibinfo {author}
  {\bibfnamefont {S.}~\bibnamefont {Chen}},\ }\bibfield  {title} {\bibinfo
  {title} {Accumulation of scale-free localized states induced by local
  non-hermiticity},\ }\href {https://doi.org/10.1103/PhysRevB.107.134121}
  {\bibfield  {journal} {\bibinfo  {journal} {Phys. Rev. B}\ }\textbf {\bibinfo
  {volume} {107}},\ \bibinfo {pages} {134121} (\bibinfo {year}
  {2023})}\BibitemShut {NoStop}%
\bibitem [{\citenamefont {Li}\ \emph {et~al.}(2023)\citenamefont {Li},
  \citenamefont {Wang}, \citenamefont {Song},\ and\ \citenamefont
  {Wang}}]{PhysRevB.108.L161409}%
  \BibitemOpen
  \bibfield  {author} {\bibinfo {author} {\bibfnamefont {B.}~\bibnamefont
  {Li}}, \bibinfo {author} {\bibfnamefont {H.-R.}\ \bibnamefont {Wang}},
  \bibinfo {author} {\bibfnamefont {F.}~\bibnamefont {Song}},\ and\ \bibinfo
  {author} {\bibfnamefont {Z.}~\bibnamefont {Wang}},\ }\bibfield  {title}
  {\bibinfo {title} {Scale-free localization and $\mathcal{PT}$ symmetry
  breaking from local non-hermiticity},\ }\href
  {https://doi.org/10.1103/PhysRevB.108.L161409} {\bibfield  {journal}
  {\bibinfo  {journal} {Phys. Rev. B}\ }\textbf {\bibinfo {volume} {108}},\
  \bibinfo {pages} {L161409} (\bibinfo {year} {2023})}\BibitemShut {NoStop}%
\bibitem [{\citenamefont {Y{\ifmmode \imath \else \i \fi{}}lmaz}\ \emph
  {et~al.}(2024)\citenamefont {Y{\ifmmode \imath \else \i \fi{}}lmaz},
  \citenamefont {Yuce},\ and\ \citenamefont {Bulutay}}]{PhysRevB.110.214206}%
  \BibitemOpen
  \bibfield  {author} {\bibinfo {author} {\bibfnamefont {B.}~\bibnamefont
  {Y{\ifmmode \imath \else \i \fi{}}lmaz}}, \bibinfo {author} {\bibfnamefont
  {C.}~\bibnamefont {Yuce}},\ and\ \bibinfo {author} {\bibfnamefont
  {C.}~\bibnamefont {Bulutay}},\ }\bibfield  {title} {\bibinfo {title} {From
  scale-free to anderson localization: A size-dependent transition},\ }\href
  {https://doi.org/10.1103/PhysRevB.110.214206} {\bibfield  {journal} {\bibinfo
   {journal} {Phys. Rev. B}\ }\textbf {\bibinfo {volume} {110}},\ \bibinfo
  {pages} {214206} (\bibinfo {year} {2024})}\BibitemShut {NoStop}%
\bibitem [{\citenamefont {Wang}\ \emph
  {et~al.}(2023{\natexlab{a}})\citenamefont {Wang}, \citenamefont {Li},
  \citenamefont {Song},\ and\ \citenamefont {Wang}}]{Wang_2023_scalefree}%
  \BibitemOpen
  \bibfield  {author} {\bibinfo {author} {\bibfnamefont {H.-R.}\ \bibnamefont
  {Wang}}, \bibinfo {author} {\bibfnamefont {B.}~\bibnamefont {Li}}, \bibinfo
  {author} {\bibfnamefont {F.}~\bibnamefont {Song}},\ and\ \bibinfo {author}
  {\bibfnamefont {Z.}~\bibnamefont {Wang}},\ }\bibfield  {title} {\bibinfo
  {title} {Scale-free non-hermitian skin effect in a boundary-dissipated spin
  chain},\ }\href {https://doi.org/10.21468/SciPostPhys.15.191} {\bibfield
  {journal} {\bibinfo  {journal} {SciPost Phys.}\ }\textbf {\bibinfo {volume}
  {15}},\ \bibinfo {pages} {191} (\bibinfo {year}
  {2023}{\natexlab{a}})}\BibitemShut {NoStop}%
\bibitem [{\citenamefont {Xie}\ \emph {et~al.}(2024)\citenamefont {Xie},
  \citenamefont {Liang}, \citenamefont {Ma}, \citenamefont {Du}, \citenamefont
  {Peng}, \citenamefont {Li}, \citenamefont {Chen}, \citenamefont {Li},
  \citenamefont {Gao},\ and\ \citenamefont {Xue}}]{PhysRevB.109.L140102}%
  \BibitemOpen
  \bibfield  {author} {\bibinfo {author} {\bibfnamefont {X.}~\bibnamefont
  {Xie}}, \bibinfo {author} {\bibfnamefont {G.}~\bibnamefont {Liang}}, \bibinfo
  {author} {\bibfnamefont {F.}~\bibnamefont {Ma}}, \bibinfo {author}
  {\bibfnamefont {Y.}~\bibnamefont {Du}}, \bibinfo {author} {\bibfnamefont
  {Y.}~\bibnamefont {Peng}}, \bibinfo {author} {\bibfnamefont {E.}~\bibnamefont
  {Li}}, \bibinfo {author} {\bibfnamefont {H.}~\bibnamefont {Chen}}, \bibinfo
  {author} {\bibfnamefont {L.}~\bibnamefont {Li}}, \bibinfo {author}
  {\bibfnamefont {F.}~\bibnamefont {Gao}},\ and\ \bibinfo {author}
  {\bibfnamefont {H.}~\bibnamefont {Xue}},\ }\bibfield  {title} {\bibinfo
  {title} {Observation of scale-free localized states induced by non-hermitian
  defects},\ }\href {https://doi.org/10.1103/PhysRevB.109.L140102} {\bibfield
  {journal} {\bibinfo  {journal} {Phys. Rev. B}\ }\textbf {\bibinfo {volume}
  {109}},\ \bibinfo {pages} {L140102} (\bibinfo {year} {2024})}\BibitemShut
  {NoStop}%
\bibitem [{\citenamefont {Wang}\ \emph {et~al.}(2025)\citenamefont {Wang},
  \citenamefont {Liu}, \citenamefont {Liu},\ and\ \citenamefont
  {Ju}}]{wang2025impurity}%
  \BibitemOpen
  \bibfield  {author} {\bibinfo {author} {\bibfnamefont {H.}~\bibnamefont
  {Wang}}, \bibinfo {author} {\bibfnamefont {J.}~\bibnamefont {Liu}}, \bibinfo
  {author} {\bibfnamefont {T.}~\bibnamefont {Liu}},\ and\ \bibinfo {author}
  {\bibfnamefont {W.}~\bibnamefont {Ju}},\ }\bibfield  {title} {\bibinfo
  {title} {Observation of impurity-induced scale-free localization in a
  disordered non-hermitian electrical circuit},\ }\href
  {https://doi.org/10.15302/frontphys.2025.014203} {\bibfield  {journal}
  {\bibinfo  {journal} {Front. Phys.}\ }\textbf {\bibinfo {volume} {20}},\
  \bibinfo {pages} {014203} (\bibinfo {year} {2025})}\BibitemShut {NoStop}%
\bibitem [{\citenamefont {Davies}\ \emph {et~al.}(2025)\citenamefont {Davies},
  \citenamefont {Barandun}, \citenamefont {Hiltunen}, \citenamefont {Craster},\
  and\ \citenamefont {Ammari}}]{davies2025twoscale}%
  \BibitemOpen
  \bibfield  {author} {\bibinfo {author} {\bibfnamefont {B.}~\bibnamefont
  {Davies}}, \bibinfo {author} {\bibfnamefont {S.}~\bibnamefont {Barandun}},
  \bibinfo {author} {\bibfnamefont {E.~O.}\ \bibnamefont {Hiltunen}}, \bibinfo
  {author} {\bibfnamefont {R.~V.}\ \bibnamefont {Craster}},\ and\ \bibinfo
  {author} {\bibfnamefont {H.}~\bibnamefont {Ammari}},\ }\bibfield  {title}
  {\bibinfo {title} {Two-scale effective model for defect-induced localization
  transitions in non-hermitian systems},\ }\href
  {https://doi.org/10.1103/PhysRevB.111.035109} {\bibfield  {journal} {\bibinfo
   {journal} {Phys. Rev. B}\ }\textbf {\bibinfo {volume} {111}},\ \bibinfo
  {pages} {035109} (\bibinfo {year} {2025})}\BibitemShut {NoStop}%
\bibitem [{\citenamefont {Guo}\ \emph {et~al.}(2024)\citenamefont {Guo},
  \citenamefont {Su}, \citenamefont {Wang}, \citenamefont {Li}, \citenamefont
  {Wang}, \citenamefont {Ruan}, \citenamefont {Du}, \citenamefont {Zheng},
  \citenamefont {Chen},\ and\ \citenamefont {Hu}}]{guo2024scaletailored}%
  \BibitemOpen
  \bibfield  {author} {\bibinfo {author} {\bibfnamefont {C.-X.}\ \bibnamefont
  {Guo}}, \bibinfo {author} {\bibfnamefont {L.}~\bibnamefont {Su}}, \bibinfo
  {author} {\bibfnamefont {Y.}~\bibnamefont {Wang}}, \bibinfo {author}
  {\bibfnamefont {L.}~\bibnamefont {Li}}, \bibinfo {author} {\bibfnamefont
  {J.}~\bibnamefont {Wang}}, \bibinfo {author} {\bibfnamefont {X.}~\bibnamefont
  {Ruan}}, \bibinfo {author} {\bibfnamefont {Y.}~\bibnamefont {Du}}, \bibinfo
  {author} {\bibfnamefont {D.}~\bibnamefont {Zheng}}, \bibinfo {author}
  {\bibfnamefont {S.}~\bibnamefont {Chen}},\ and\ \bibinfo {author}
  {\bibfnamefont {H.}~\bibnamefont {Hu}},\ }\bibfield  {title} {\bibinfo
  {title} {Scale-tailored localization and its observation in non-hermitian
  electrical circuits},\ }\href {https://doi.org/10.1038/s41467-024-53434-8}
  {\bibfield  {journal} {\bibinfo  {journal} {Nature Communications}\ }\textbf
  {\bibinfo {volume} {15}},\ \bibinfo {pages} {9120} (\bibinfo {year}
  {2024})}\BibitemShut {NoStop}%
\bibitem [{\citenamefont {Fu}\ and\ \citenamefont
  {Zhang}(2023)}]{fu2023hybrid}%
  \BibitemOpen
  \bibfield  {author} {\bibinfo {author} {\bibfnamefont {Y.}~\bibnamefont
  {Fu}}\ and\ \bibinfo {author} {\bibfnamefont {Y.}~\bibnamefont {Zhang}},\
  }\bibfield  {title} {\bibinfo {title} {Hybrid scale-free skin effect in
  non-hermitian systems: A transfer matrix approach},\ }\href
  {https://doi.org/10.1103/PhysRevB.108.205423} {\bibfield  {journal} {\bibinfo
   {journal} {Phys. Rev. B}\ }\textbf {\bibinfo {volume} {108}},\ \bibinfo
  {pages} {205423} (\bibinfo {year} {2023})}\BibitemShut {NoStop}%
\bibitem [{\citenamefont {Long}\ and\ \citenamefont {Li}(2025)}]{nnpf-8pxq}%
  \BibitemOpen
  \bibfield  {author} {\bibinfo {author} {\bibfnamefont {S.}~\bibnamefont
  {Long}}\ and\ \bibinfo {author} {\bibfnamefont {L.}~\bibnamefont {Li}},\
  }\bibfield  {title} {\bibinfo {title} {Concurrent skin-scale-free
  localization and criticality under m\"obius boundary conditions in a
  non-hermitian ladder},\ }\href {https://doi.org/10.1103/nnpf-8pxq} {\bibfield
   {journal} {\bibinfo  {journal} {Phys. Rev. B}\ }\textbf {\bibinfo {volume}
  {112}},\ \bibinfo {pages} {075107} (\bibinfo {year} {2025})}\BibitemShut
  {NoStop}%
\bibitem [{\citenamefont {Zhang}\ \emph {et~al.}(2025)\citenamefont {Zhang},
  \citenamefont {Su},\ and\ \citenamefont {Chen}}]{PhysRevB.111.L140201}%
  \BibitemOpen
  \bibfield  {author} {\bibinfo {author} {\bibfnamefont {Y.}~\bibnamefont
  {Zhang}}, \bibinfo {author} {\bibfnamefont {L.}~\bibnamefont {Su}},\ and\
  \bibinfo {author} {\bibfnamefont {S.}~\bibnamefont {Chen}},\ }\bibfield
  {title} {\bibinfo {title} {Scale-free localization versus anderson
  localization in unidirectional quasiperiodic lattices},\ }\href
  {https://doi.org/10.1103/PhysRevB.111.L140201} {\bibfield  {journal}
  {\bibinfo  {journal} {Phys. Rev. B}\ }\textbf {\bibinfo {volume} {111}},\
  \bibinfo {pages} {L140201} (\bibinfo {year} {2025})}\BibitemShut {NoStop}%
\bibitem [{\citenamefont {Wang}\ \emph
  {et~al.}(2023{\natexlab{b}})\citenamefont {Wang}, \citenamefont {Jen},\ and\
  \citenamefont {You}}]{PhysRevB.108.085418}%
  \BibitemOpen
  \bibfield  {author} {\bibinfo {author} {\bibfnamefont {Y.-C.}\ \bibnamefont
  {Wang}}, \bibinfo {author} {\bibfnamefont {H.~H.}\ \bibnamefont {Jen}},\ and\
  \bibinfo {author} {\bibfnamefont {J.-S.}\ \bibnamefont {You}},\ }\bibfield
  {title} {\bibinfo {title} {Scaling laws for non-hermitian skin effect with
  long-range couplings},\ }\href {https://doi.org/10.1103/PhysRevB.108.085418}
  {\bibfield  {journal} {\bibinfo  {journal} {Phys. Rev. B}\ }\textbf {\bibinfo
  {volume} {108}},\ \bibinfo {pages} {085418} (\bibinfo {year}
  {2023}{\natexlab{b}})}\BibitemShut {NoStop}%
\bibitem [{\citenamefont {Ke}\ \emph {et~al.}(2023)\citenamefont {Ke},
  \citenamefont {Huang}, \citenamefont {Liu}, \citenamefont {Kivshar},\ and\
  \citenamefont {Lee}}]{PhysRevLett.131.103604}%
  \BibitemOpen
  \bibfield  {author} {\bibinfo {author} {\bibfnamefont {Y.}~\bibnamefont
  {Ke}}, \bibinfo {author} {\bibfnamefont {J.}~\bibnamefont {Huang}}, \bibinfo
  {author} {\bibfnamefont {W.}~\bibnamefont {Liu}}, \bibinfo {author}
  {\bibfnamefont {Y.}~\bibnamefont {Kivshar}},\ and\ \bibinfo {author}
  {\bibfnamefont {C.}~\bibnamefont {Lee}},\ }\bibfield  {title} {\bibinfo
  {title} {Topological inverse band theory in waveguide quantum
  electrodynamics},\ }\href {https://doi.org/10.1103/PhysRevLett.131.103604}
  {\bibfield  {journal} {\bibinfo  {journal} {Phys. Rev. Lett.}\ }\textbf
  {\bibinfo {volume} {131}},\ \bibinfo {pages} {103604} (\bibinfo {year}
  {2023})}\BibitemShut {NoStop}%
\bibitem [{\citenamefont {Elaydi}(2005)}]{elaydi2005introduction}%
  \BibitemOpen
  \bibfield  {author} {\bibinfo {author} {\bibfnamefont {S.~N.}\ \bibnamefont
  {Elaydi}},\ }\href@noop {} {\emph {\bibinfo {title} {An Introduction to
  Difference Equations}}},\ \bibinfo {edition} {3rd}\ ed.\ (\bibinfo
  {publisher} {Springer},\ \bibinfo {address} {New York},\ \bibinfo {year}
  {2005})\BibitemShut {NoStop}%
\bibitem [{\citenamefont {Kelley}\ and\ \citenamefont
  {Peterson}(2001)}]{kelley2001difference}%
  \BibitemOpen
  \bibfield  {author} {\bibinfo {author} {\bibfnamefont {W.~G.}\ \bibnamefont
  {Kelley}}\ and\ \bibinfo {author} {\bibfnamefont {A.~C.}\ \bibnamefont
  {Peterson}},\ }\href@noop {} {\emph {\bibinfo {title} {Difference Equations:
  An Introduction with Applications}}},\ \bibinfo {edition} {2nd}\ ed.\
  (\bibinfo  {publisher} {Academic Press},\ \bibinfo {address} {New York},\
  \bibinfo {year} {2001})\BibitemShut {NoStop}%
\end{thebibliography}
\end{document}